\documentclass[
    aps,
    pra,
    nofootinbib,
    nobibnotes,
    reprint,
    superscriptaddress,
    floatfix,
    longbibliography
]{revtex4-2}

 \usepackage{amsfonts}
 \usepackage{amssymb}
 \usepackage{mathbbol}
 \usepackage{siunitx}
 \usepackage{braket}

 \usepackage{filemod, float, graphicx, amsmath, xcolor, mathtools, dsfont, tabularx, hyperref, empheq, multirow} 
 \usepackage[nameinlink, capitalize]{cleveref}

\DeclareMathAlphabet{\stdmathbb}{U}{msb}{m}{n}

 \makeatletter
 \DeclareRobustCommand\ket[1]{%
  \@ifnextchar\bra{\k@t{#1}\!}{\k@t{#1}}%
 }
 \newcommand\k@t[1]{{|{#1}\rangle}}
 \makeatother

\usepackage{etoolbox} 

\makeatletter
\newcommand{\dummylabel}[2]{\def\@currentlabel{#2}\label{#1}}
\makeatother

\makeatletter
\newcounter{edfigure}
\renewcommand{\theedfigure}{\arabic{edfigure}}

\newenvironment{edfigure*}[1][]{
  \begin{figure*}[#1]
    \def\@captype{edfigure}%
    \def\fnum@edfigure{{Extended Data Fig. \theedfigure}}%
}{
  \end{figure*}
}
\makeatother

\makeatletter
\newcommand{\ext@edfigure}{Extended Data Fig.}
\makeatother



\crefname{edfigure}{Extended Data Fig.}{Extended Data Figs.}
\Crefname{edfigure}{Extended Data Fig.}{Extended Data Figs.}

\begin{document}
 \title{An Out-of-Lamb-Dicke Optimization Scheme for Multi-Level Trapped-Ion Gates}

\author{Agustin Valdes Martinez}
\email{avaldesm@uchicago.edu}
\altaffiliation[Present address: ]{University of Chicago, Chicago, Illinois, USA}
\affiliation{Massachusetts Institute of Technology, Cambridge, Massachusetts, USA}
\affiliation{Lincoln Laboratory, Massachusetts Institute of Technology, Lexington, Massachusetts, USA}

 \author{Kyle DeBry}
 \affiliation{Massachusetts Institute of Technology, Cambridge, Massachusetts, USA}
 \affiliation{Lincoln Laboratory, Massachusetts Institute of Technology, Lexington, Massachusetts, USA}

 \author{Alexandra Plocki}
 \affiliation{Massachusetts Institute of Technology, Cambridge, Massachusetts, USA}
 \affiliation{Lincoln Laboratory, Massachusetts Institute of Technology, Lexington, Massachusetts, USA}
 
 \author{Robert McConnell}
 \affiliation{Lincoln Laboratory, Massachusetts Institute of Technology, Lexington, Massachusetts, USA}

 \author{Colin D. Bruzewicz}
 \affiliation{Lincoln Laboratory, Massachusetts Institute of Technology, Lexington, Massachusetts, USA}

 \author{John Chiaverini}
 \altaffiliation[Present address: ]{IonQ, Inc., Boston, MA, USA}
 \affiliation{Massachusetts Institute of Technology, Cambridge, Massachusetts, USA}
 \affiliation{Lincoln Laboratory, Massachusetts Institute of Technology, Lexington, Massachusetts, USA}

 \author{Isaac L. Chuang}
 \affiliation{Massachusetts Institute of Technology, Cambridge, Massachusetts, USA}

 \date{December 2026} 

\begin{abstract}
Multi-level entangling gates, which entangle large manifolds of internal states of trapped ions, are an emerging tool for increasing the performance of a quantum system without increasing the number of ions. However, these gates are especially sensitive to breakdown of the Lamb-Dicke approximation, exhibiting large infidelities even in the absence of experimental noise. In this work, we present an efficient, fifth-order Magnus expansion scheme that finds pulse sequences minimizing this infidelity. We provide numerical results showing a two-order-of-magnitude infidelity reduction for certain multi-level gates. We also experimentally verify these pulse sequences in single-ion experiments, showing that the phase-space trajectories of three internal states can be made insensitive to out-of-Lamb-Dicke effects. These results establish our pulse shaping scheme as a practical route to suppressing these errors in multi-level trapped-ion gates.

\end{abstract}

\maketitle


Efficiently utilizing the internal structure of trapped ions offers a route toward increasing the capabilities of quantum processors. Trapped-ion qubits already exhibit high-fidelity state preparation, measurement, and logical operations \cite{Bruzewicz2019}. The same long-lived states and precise control over them can be leveraged to manipulate quantum information across larger atomic manifolds. Rather than restricting each ion to qubit encodings, qudits use multiple atomic levels to represent higher dimensional quantum information \cite{Ringbauer2022, Hrmo2023, Quinn2026, Gregory2026, Wang2025, Shi2025, Low2025, Low2026}. Single-ion logical qubits encode a protected, two-dimensional subspace within a larger atomic manifold \cite{debry2025, Li2025}; this approach allows for local detection and correction of errors, potentially reducing the physical overhead required for fault-tolerant computation. Both approaches rely on coherent control over many internal states, and extending them to multi-ion quantum information processing (QIP) requires entangling operations that act on entire manifolds of states. These multi-level entangling gates have recently been demonstrated \cite{debry2026}, providing the operations needed to exploit large atomic Hilbert spaces.

\begin{figure*}
    \centering
    \includegraphics[width=1\linewidth]{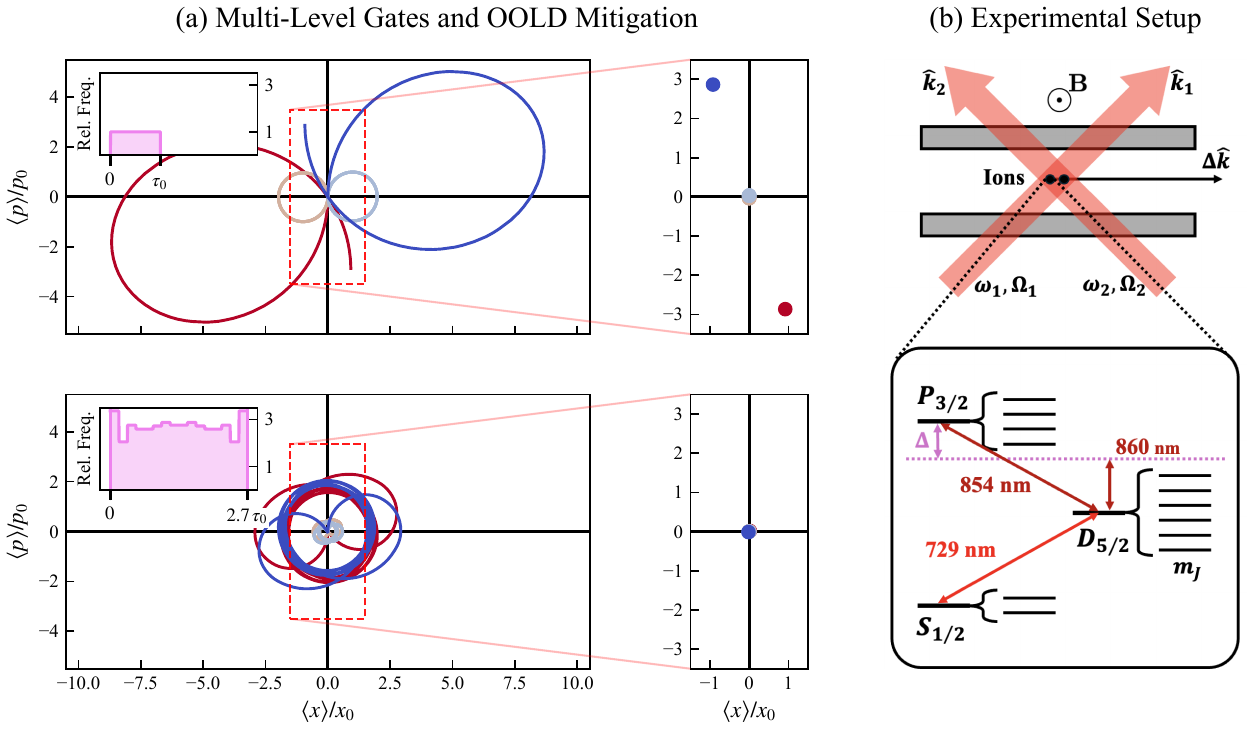}
    \caption{(a) Rotating-frame phase space trajectories for the logical qubit gate with dimensionless quadratures $\langle x\rangle/x_0=2\mathrm{Re}[\alpha]$ and $\langle p\rangle/p_0=2\mathrm{Im}[\alpha]$ for coherent state parameter $\alpha$, where $x_0=\sqrt{\hbar/(2m\omega_{\mathrm{COM}})}$ and $p_0=\sqrt{\hbar m\omega_{\mathrm{COM}}/2}$; $m$ is the single-ion mass and $\omega_{\mathrm{COM}}$ is the axial trap frequency. The dark red and blue curves correspond to the strongest SDF components: $M = +5$ and $M = -5$, respectively; similarly, the light red and blue curves correspond to the weakest SDF components $M  = +1$ and $M = -1$, respectively. Top row: unshaped (rectangular) gate with gate time $\tau_0$ and corresponding phase space trajectory end points. Bottom row: example frequency-modulated pulse sequence, with gate time $\sim 2.7 \tau_0$, optimized to mitigate the OOLD error. The resulting phase space end points now lie much closer to the origin. (b) Two trapped $^{40}$Ca$^{+}$ ions are irradiated by a pair of horizontally polarized Raman beams crossing at a $90^{\circ}$ angle, whose effective wave-vector $\Delta \hat{k} \parallel \hat{k}_2 - \hat{k}_1$ lies along the trap axis, resulting in our desired entangling unitary. The beams operate at $\sim \SI{860}{\nano\meter}$, detuned $\Delta \approx \SI{2.4}{\tera\hertz}$ from the $\SI{854}{\nano\meter}$ transition. The entangling gate fidelity depends on the laser frequency difference between the beams $\delta = \omega_2 - \omega_1$, and effective ``gate'' Rabi frequency $\Omega = \Omega_1\Omega_2 /(2\Delta)$; $\Omega_1$ and $\Omega_2$ are the $D_{5/2}\leftrightarrow P_{3/2}$ couplings afforded by each beam. }
    \label{fig:summary_fig}
\end{figure*}

Multi-level entangling gates, however, are particularly susceptible to an intrinsic source of error: they drive the ions' motion outside the Lamb-Dicke regime even when the two-ion Lamb-Dicke parameter $\eta$ is small. In geometric-phase gates, different pairs of internal states experience spin-dependent forces (SDFs) of different strengths, and each pair must trace a closed trajectory in motional phase space while accumulating the correct geometric phase. For the logical qubit gate considered here, these forces scale with the total (two-ion) spin projection $M$, and the maximum motional occupation scales as $M^2$, reaching $25$ quanta for the strongest-force component. These large motional excursions invalidate the linearized ion-motion interaction, distorting the trajectories and preventing their simultaneous closure, resulting in residual spin-motion entanglement (see the top of Figure~\ref{fig:summary_fig}a). For $\eta = 0.1$ and in the absence of experimental noise, these out-of-Lamb-Dicke (OOLD) errors produce gate infidelities of order $10^{-1}$ for uncalibrated gates. Further, because the nonlinear corrections depend on the internal-state pair via $M$, recalibration of the gate parameters cannot generally restore the trajectories and their geometric phases for all $M$ simultaneously. Consequently, even optimally calibrated gates retain infidelities of order $10^{-2}$.

Pulse shaping is a standard tool for suppressing residual spin-motion entanglement in trapped-ion gates, but most existing approaches do not explicitly target OOLD errors. Existing techniques include frequency modulation \cite{Leung2018}, such as adiabatic frequency ramping \cite{Hughes2025, Bowers2026}, phase modulation \cite{Green2015, Milne2020}, such as Walsh modulation \cite{Hayes2012, Ball2015}, and multi-tone driving \cite{Shapira2018}. These methods are typically developed within the Lamb-Dicke approximation to suppress residual spin-motion entanglement and improve robustness against control errors. More recently, Anikin et al. \cite{Anikin2026} studied OOLD nonlinearities in the preparation of multi-ion GHZ states and introduced an analytic echoed-lemniscate trajectory designed to cancel the leading perturbative error. However, their prescribed trajectories do not directly minimize our multi-level gate infidelities and can still involve large phase space excursions that leave the gate susceptible to other motional errors. Thus, an efficient method for minimizing OOLD error in the multi-level entangling gate setting remains needed.

Our approach is to make the OOLD infidelity itself the cost function, evaluating it efficiently and differentiably to enable gradient-based optimization. The two-ion, six-level gates considered in Ref.~\cite{debry2026} must be simulated in a Hilbert space of dimension $6\times 6\times n_{\text{cutoff}}$, where the Fock cutoff $n_{\text{cutoff}}$ must be made large to capture the highly excited trajectories. Thus, optimization against a full ODE-integrator is computationally expensive. Instead, we retain the leading nonlinear correction to the ion-motion interaction through a third-order expansion in $\eta$ and construct an approximate, differentiable propagator using a fifth-order Magnus expansion. The expansion is then computed efficiently via correspondence to the Dyson expansion. This approach, generalized from Kirchhoff \textit{et al.} \cite{Kirchhoff}, allows us to compute both the approximate infidelity and its gradients as functions of laser-pulse parameters, enabling fast gradient-based optimization of piecewise-constant pulse sequences. We specialize to frequency modulation (FM) because it is the most convenient pulse shaping technique to implement on our hardware.

Using FM alone, our optimized sequences reduce the infidelity of a logical qubit entangling gate by more than two orders of magnitude relative to a calibrated rectangular pulse. This works because the optimized sequences replace large phase space excursions with many smaller ones, such that the ions rarely sample the nonlinear part of the drive field. For a representative gate with $\eta=0.1$, the optimized sequences successfully close the phase space trajectories while accumulating the correct geometric phases (see the bottom of Figure~\ref{fig:summary_fig}a), resulting in simulated state infidelities  of order $10^{-4}$. In comparisons at equal gate duration, our sequences reduce OOLD infidelity by factors of up to $8.1$ and $6.5$ relative to Walsh modulation and adiabatic frequency ramping, respectively, and by up to three orders of magnitude relative to multi-loop rectangular pulses. Further, we demonstrate an order-of-magnitude infidelity reduction over lemniscate pulse-shaping at $\eta \gtrsim 0.1$ using $32$-pulse sequences, with the crossover near $\eta\approx 0.05$. 

We test the predicted suppression of  OOLD-induced residual motion through two  single-ion experiments. First, a shaped pulse returns the most strongly driven internal state close to its motional ground state at the predicted closure time, reducing its residual mean motional occupation $\overline{n}$ from approximately $0.91$ to a value consistent with zero ($\overline{n} < 0.019$). Second, we demonstrate simultaneous suppression of residual motion for three internal states with different SDFs, reducing the occupation of the strongest-force component from approximately $1.44$ to a value consistent with zero ($\overline{n} < 0.021$). These single-ion measurements test the motional-closure part of the scheme; measuring the two-ion gate fidelity, including the geometric phases, is left for future work.

In Section~\ref{sec:mlg}, we introduce the multi-level gates and detail their unique susceptibility to OOLD errors. We develop the differentiable OOLD error model in Section~\ref{sec:oold_optimized}; Section~\ref{sec:numerical_results} discusses the numerical results after optimizing against the constructed loss function. Finally, Section~\ref{sec:experimental_results} describes the single-ion experimental validation.

\section{Multi-level Gates and Out-of-Lamb-Dicke Errors}
\label{sec:mlg}
\begin{figure*}
    \centering
    \includegraphics[width=\linewidth]{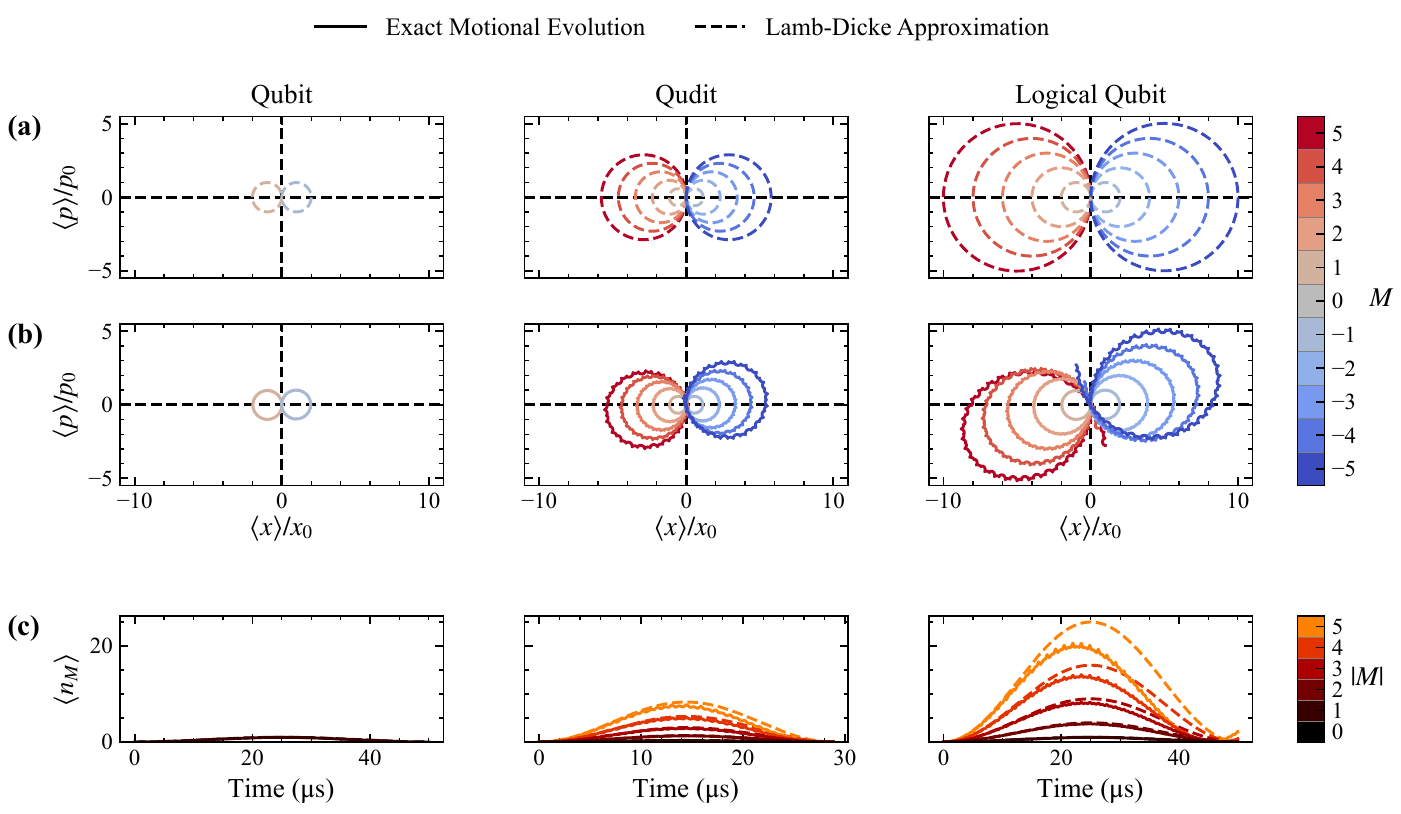}
    \caption{(Row a) Phase space trajectories for qubit, qudit, and logical qubit gates under the Lamb-Dicke approximation for the various unique values of $M = m_J + m_J'$. (Row b) Same as (a) but with the exact motional evolution described by the full displacement operator $\hat{D}(\beta)$. Higher order terms in $\hat{D}(\beta)$ result in loop distortion and make the loops no longer close, resulting in residual spin-motion entanglement. This row is computed without the RWA; the oscillations on the trajectories are caused by counter-rotating terms. (Row c) motional excitation over the course of the gate time for the various unique values of $|M|$ under the Lamb-Dicke approximation (dashed) and with the full displacement operator (solid). For qudit and logical qubit gates, large $\langle n_M\rangle$ leads to breakdown of the usual Lamb-Dicke regime condition. The Fock cutoff for these simulations is set to 100 quanta to ensure that dynamics from the highly excited harmonic oscillator states are included. We take $\Omega=  2\pi \times \SI{200}{\kilo\hertz}$ and $\eta = 0.1$ to generate these curves.}
    \label{fig:various_gates}
\end{figure*}
Here we establish the theoretical description of multi-level entangling gates and examine the limitations of the Lamb-Dicke approximation, first by considering the ideal gate dynamics and then quantifying how higher-order motional terms degrade multi-level gate fidelity. We consider multi-level gates acting on metastable fine-structure manifolds in trapped ions, whose many long-lived states provide a natural setting for these operations \cite{Allcock2021, Kang2023}. In particular, the $D_{5/2}$ manifold of $^{40}$Ca$^{+}$ contains six long-lived Zeeman states that can be used either as a qudit with Hilbert-space dimension $d=6$, or as the physical space for a logical qubit. Here, we focus on the single-ion logical qubit encoding of Ref.~\cite{debry2025} and the entangling operation demonstrated in Ref.~\cite{debry2026}. The logical codewords $|0_L\rangle$ and $|1_L\rangle$ are Schr\"odinger-cat spin states of the manifold \cite{Omanakuttan2024}, also known as spin-binomial states \cite{Chiesa2020}, for which a universal set of bias-preserving logical gates can be constructed \cite{Gupta2024}. In the Zeeman eigenbasis, these are\footnote{These are written in a different convention from the usual spin cat codewords, but are functionally equivalent under a Hadamard-type transformation.} 

\begin{equation}
\begin{aligned}
|0_L\rangle
&= \frac{1}{4\sqrt{2}}\Bigl(
   |-5/2\rangle - \sqrt{5}|-3/2\rangle
   + \sqrt{10}|-1/2\rangle \\
&\qquad {}- \sqrt{10}|+1/2\rangle
   + \sqrt{5}|+3/2\rangle - |+5/2\rangle
   \Bigr)
\end{aligned}
\end{equation}

\begin{equation}
\begin{aligned}
|1_L\rangle
&= \frac{1}{4\sqrt{2}}\Bigl(
   |-5/2\rangle + \sqrt{5}|-3/2\rangle
   + \sqrt{10}|-1/2\rangle \\
&\qquad {}+ \sqrt{10}|+1/2\rangle
   +\sqrt{5}|+3/2\rangle + |+5/2\rangle
   \Bigr)
\end{aligned}
\end{equation}
 The desired entangling operation is performed by a unitary of the form $\hat{U} = \exp{\left[-i\theta (\hat{J}_z \otimes \hat{J}_z)\right]}$, where $\hat{J}_z = 1/2 \cdot \text{diag}\left(+5, +3, +1, -1, -3, -5\right)$ is the dimensionless $z$-component angular-momentum operator satisfying $\hat{J}_z |m_J\rangle =  m_J |m_J\rangle$ for Zeeman basis states $|m_J\rangle$, and $\theta$ is the entangling gate angle. For $\theta = \pi$, the gate takes $|0_L\rangle |0_L\rangle \rightarrow (|0_L\rangle |0_L\rangle -i |1_L\rangle |1_L\rangle)/\sqrt{2}$, up to local $\hat{J}_z^2$ rotations on each ion, entangling the entire manifold in a single shot \cite{debry2026, Gupta2024}. Importantly, $\hat{U}$ acts on superpositions of all manifold sub-levels. It can be realized in the laboratory by engineering the two-ion interaction $H = \hbar\Omega (\hat{J}_z \otimes \mathds{1} + \mathds{1} \otimes \hat{J}_z)\cos(kx - \omega t)$ \cite{Roos2008} using a pair of Raman beams in the geometry shown in  Figure~\ref{fig:summary_fig}b. Hereafter, we express Hamiltonians in angular frequency units, taking $\hbar=1$. The resulting interaction is a geometric phase gate: each internal-state pair experiences a SDF, traces a trajectory in motional phase space, and acquires a geometric phase related to the enclosed area. When $\theta=\pi$, the logical qubit gate produces one e-bit of entanglement entropy, where one e-bit denotes the entanglement entropy of a maximally entangled pair of qubits. Remarkably, the same mechanism can also be used to maximally entangle two $D_{5/2}$ qudits when $\theta=\pi/3$, producing $\log_2(6)\approx 2.585$ e-bits of entanglement entropy. 

We refer to this class of operations as ``multi-level gates" because all six Zeeman sub-levels in the manifold participate in the interaction. There are $6^2=36$ internal-state pairs $|m_J, m_J'\rangle$, each associated with a SDF proportional to $M = m_J + m_J'$ for the center-of-mass (COM) motional mode, where $m_J$ and $m_J'$ denote spin components from each of the ions' $D_{5/2}$ manifold. In the phase-space picture, a high-fidelity gate requires that two conditions be met: (1) all relevant trajectories  close while (2) simultaneously enclosing the correct relative areas. Condition (1), which we refer to as ``closure," guarantees that by the end of the gate, the spin and the motion are completely disentangled. For condition (2), the amount of entanglement accrued by the spin states is determined by the geometric phase accrued by SDF component $M$, $\Phi_M$, which is proportional to the area enclosed by the associated phase space trajectory.  In particular, it must be true that, modulo $2\pi$, 
\begin{align}
\Phi_M =
    \begin{cases}
    \frac{1}{6} \pi M^2, & \text{for qudit gates}\\[4pt]
    \frac{1}{2}\pi M^2, & \text{for logical qubit gates}
    \end{cases}
\end{align} 
to satisfy condition (2). To determine the gate parameters that satisfy these requirements, we consider the coupling between the ions' internal states and their shared motion, starting with the usual Lamb-Dicke regime treatment. 

\subsection{Multi-level Gates in the Lamb-Dicke Regime}

For two ions in a harmonic trap with axial frequency $\omega_{\text{COM}}$, interaction with the Raman drive is given by\footnote{This Hamiltonian neglects tensor light shift terms, which produce force components that go as $m_J^2$. While these tensor light shifts are not generally small, they can be compensated with single-ion rotations \cite{debry2026}.}
\begin{align}
H_I = \frac{\Omega}{2} \sum_{m_J, m_J'}&(m_J + m_J') 
|m_J\rangle\langle m_J| \otimes |m_J'\rangle\langle m_J'| \notag\\
&\otimes \hat{D}\left(\beta = i\eta e^{i\omega_{\text{COM}}t}\right) 
e^{i(\Delta\phi_0 - \delta t)} + \text{h.c.}
\label{eqn:int_hamiltonian}
\end{align}
in the interaction picture, where $\delta$ is the difference in frequency between the two applied laser beams, $\Delta \phi_0$ is the initial phase difference of those beams, $\Omega$ is the gate Rabi frequency, and $\eta$ is the two-ion Lamb-Dicke parameter. We assume only the COM motional mode is driven and that the ions are full integer wavelengths apart. $H_{I}$ serves to couple the internal state manifolds to the ions' shared motion. The full, unapproximated coupling is given by displacement operator $\hat{D}(\beta)$. It is common in the literature to truncate $\hat{D}(\beta)$ to first order under the Lamb-Dicke approximation \cite{Leibfried2003, Wineland1998, haeffner2008}, which is valid formally when $\eta^2 (2\langle n_M \rangle+1) \ll 1$, where $\langle n_M \rangle$ is the instantaneous mean motional occupation explored during the gate for each internal-state pair with SDF component $M$. Crucially, this validity condition must be met for all $M$ and at all times during the gate. After this first-order expansion and a rotating-wave approximation (RWA), an ideal geometric phase gate can be obtained for a fixed Rabi frequency $\Omega$ by setting interaction time $\tau$ and motional detuning $\delta_g = \delta - \omega_{\text{COM}}$ to their nominal values:

\begin{align}
    \tau_{0} = \frac{2\pi}{\eta\Omega\sqrt{J_{\text{eff}}+1/2}} \qquad
    \nu = \frac{2\pi}{\tau_0}
    \label{eqn:nominal}
\end{align}
where $J_{\text{eff}} = 5/2$ for qudit gates and $J_{\text{eff}}=1/2$ for qubit and logical qubit gates. Here, $J_{\text{eff}}$ denotes the effective spin of the encoded information: for the $d= 6$ qudit gate, all six levels participate in an effective spin-$5/2$ system; the logical qubit gate acts on effective spin-$1/2$ logical qubits encoded in the manifold. The idealized phase space trajectories for the multi-level gates under the Lamb-Dicke approximation are plotted in row (a) of Figure~\ref{fig:various_gates}, for which all loops close, the accrued geometric phase is correct, and the resulting gate infidelity is exactly zero. 

\subsection{Lamb-Dicke Approximation Breakdown}

The validity of this description depends on the motional excitation of the ions during the interaction, which can become substantial for multi-level gates. Row (c) of Figure~\ref{fig:various_gates} shows that for the multi-level gates, the motional occupations $\langle n_M \rangle$ become large during the gate evolution, especially for the logical qubit gate, suggesting that the Lamb-Dicke approximation from the previous section is not well-justified. Including the full motional displacement operator from Equation~\eqref{eqn:int_hamiltonian} reveals the erroneous OOLD dynamics (see row (b) of Figure~\ref{fig:various_gates}). For conventional qubit gates, these OOLD corrections are small since $\langle n_M \rangle \le 1$ throughout the gate. For qudit and logical qubit gates, however, the largest $|M|$ components result in highly excited motional occupations. The maximum value of $\langle n_M \rangle$ is given by $1/3 |M|^2$ for qudit gates and $|M|^2$ for logical qubit gates. The nonlinearities resulting from this large $\langle n_M \rangle$ lead to visibly distorted and open loops, with the effect being especially pronounced for the logical qubit gate, where $\langle n_M \rangle$ reaches a maximum of $25$ quanta for $|M| = 5$. To close all loops simultaneously while also accumulating the correct relative phases, the strongest force components must make large motional excursions while the weakest components sweep their requisite phase space areas. These large excursions then violate the standard Lamb-Dicke condition $\eta^2(2\langle n_M \rangle +1)\ll 1$, even when the Lamb-Dicke parameter itself is small. Thus, the multi-level gate mechanism is intrinsically susceptible to OOLD errors.

\begin{figure}
    \centering
    \includegraphics[width=1\linewidth]{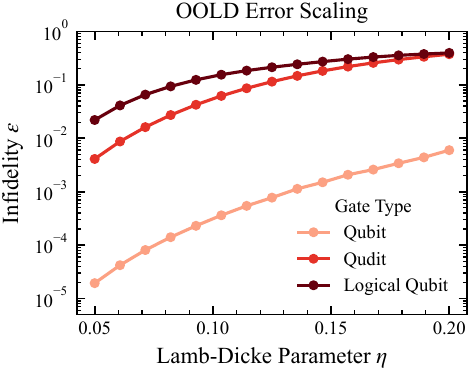}
    \caption{Infidelity scaling with two-ion Lamb-Dicke parameter $\eta$ for the various gates of interest. These are uncalibrated infidelities for otherwise ideal gates (the RWA is assumed), such that the error is attributable only to motional terms beyond the Lamb-Dicke approximation. For each point, the nominal gate time $\tau = \tau_0$ and motional detuning $\delta_g = \nu$ are chosen with $\Omega = 2\pi \times \SI{200}{\kilo\hertz}$.}
    \label{fig:error_scaling_and_decomp}
\end{figure}

We show the resulting impact on gate fidelity in Figure~\ref{fig:error_scaling_and_decomp}, which compares the uncalibrated infidelity for qubit, qudit, and logical qubit gates as a function of $\eta$. While conventional qubit gates remain comparatively unaffected, both multi-level gates exhibit overwhelming OOLD error, with the logical qubit gate being the most affected over the parameter range considered.

Importantly, OOLD error cannot generally be removed by simply recalibrating the unshaped, rectangular-pulse gate time or detuning. The nonlinear correction depends on the internal-state pair through $|M|$, so a change in a global gate parameter such as $\tau$, $\delta_g$, or $\Omega$ cannot simultaneously correct the phase and loop-closure errors for all trajectories. In Section~\ref{sec:numerical_results}, we find that optimally calibrating an unshaped gate results in modest improvement, with infidelities remaining well above representative fault-tolerance thresholds \cite{Fowler2012} for $\eta = 0.1$. Even in experiments where OOLD error is not yet the dominant noise source, it represents a fundamental limitation of the multi-level gate mechanism. Mitigating this error is therefore necessary for multi-level trapped-ion gates to remain viable as other technical errors are reduced.


\section{A Differentiable Model of OOLD Errors}
\label{sec:oold_optimized}

The state-dependent nature of the OOLD error suggests that high-fidelity multi-level gates require additional control beyond a single unshaped pulse. In this work, we mitigate OOLD error through laser pulse shaping. Following an approach similar to \cite{steane2014}, we first derive an approximate semi-analytic expression for the infidelity, $\tilde{\epsilon}$, that captures the leading OOLD contributions. We then parameterize $\tilde{\epsilon}$ in terms of profiles on the effective Raman amplitude, frequency, and phase. These parameters, found by minimizing $\tilde{\epsilon}$ numerically, provide the additional control needed to simultaneously close all phase space loops and accrue the correct geometric phases on them. 
\subsection{The Effective Hamiltonian}
A semi-analytic $\tilde{\epsilon}$ enables fast estimation of the gate infidelity and its gradients with respect to the pulse shaping parameters; solutions to the optimization problem can then be evaluated once in QuTiP \cite{qutip5} for validation. The first step toward deriving $\tilde{\epsilon}$ is to identify which terms in the full displacement operator $\hat{D}(\beta = i\eta e^{i\omega_{\text{COM}}t})$ are most relevant by expanding it in powers of $\eta$ \cite{Sameti2021}. This is motivated by the fact that, in the Lamb-Dicke approximation, one takes $\hat{D}(\beta) = \exp\left(\beta \hat{a}^{\dagger} - \beta^* \hat{a}\right) \approx \mathds{1} + \beta \hat{a}^{\dagger} - \beta^* \hat{a}$. That is, the ion pair only samples the linear part of the effective optical field created by the interfering Raman beams. But as shown in the previous section, the spatial wavefunction of the ions becomes highly excited, such that it samples beyond this linear approximation. By including higher orders in $\hat{D}(\beta)$, we arrive at a Hamiltonian adequately describing the OOLD physics. 

The importance of higher-order terms in $\hat{D}(\beta)$ depends not only on $\eta$, but also on the motional excitation explored during the gate \cite{Leibfried2003_reference}. In particular, the matrix elements of the linear and cubic terms scale approximately as $\eta\sqrt{\langle n_M\rangle}$ and $\eta^3\langle n_M\rangle^{3/2}$, respectively, so their relative magnitude is of order $\eta^2\langle n_M\rangle$. For the logical qubit gate, this quantity can reach $0.25$ at $\eta=0.1$, making the cubic correction significant. Because the Raman drive is tuned near the first motional sideband, the RWA retains only components with net phonon-number change $\Delta n=\pm 1$, making even-order terms off-resonant. Thus, we expect the leading OOLD correction to come from the third-order terms. In Appendix~\ref{app:eff_hamiltonian_derivation}, we confirm this expectation numerically using QuTiP, and in Appendix~\ref{app:hamiltonian_benchmark}, we assess the accuracy of the RWA against the full interaction Hamiltonian.

After expanding Equation \eqref{eqn:int_hamiltonian} to third order and taking the RWA for each expansion term, we obtain the effective Hamiltonian
\begin{align}
    \tilde{H}_I = A(t) \sum_z e^{-i\left[\delta_g\int_{0}^{t}P(t')dt' -\Delta\phi(t)\right]} \hat{O}_z + \text{h.c.}
    \label{eqn:eff_H1}
\end{align}
where
\begin{align}
    \hat{O}_z = \frac{i \eta \Omega_z}{2} e^{i\Delta\phi_0} |z\rangle\langle z| \otimes  \left[ \left(1 - \frac{\eta^2}{2}\right) \hat{a}^{\dagger} - \frac{\eta^2}{2} \hat{a}^{\dagger} \hat{N} \right]
    \label{eqn:eff_H2}
\end{align}
We have allowed for pulse shaping by appending profiles $A(t)$ and $P(t)$ to the amplitude and motional detuning, respectively, as well as a phase shift function $\Delta\phi(t)$. $z$ is the two-ion index associated with the internal state $|z\rangle = |z_1\rangle \otimes |z_2\rangle$, where $z_1, z_2$ are single-ion indices running from $0$ to $5$. In this way, $z$ enumerates the $36$ possible $m_J, m_J'$ pairs across the two $D_{5/2}$ manifolds. The Rabi frequency associated with each $z$ is $\Omega_z = [(5/2 - z_1) + (5/2 - z_2)]\Omega$. The effective Hamiltonian belongs to the Hilbert space $\mathcal{H} = \mathcal{H}_{\text{int}} \otimes \mathcal{H}_{\text{mot}}$, whose states are tensor products of the two-ion internal states $|z\rangle$ and the harmonic oscillator states of the motional mode $|n_{\text{mot}}\rangle$. The first term in brackets in Equation~\eqref{eqn:eff_H2} gives the usual linear SDF, with a small third-order correction to its strength. The second term is the leading nonlinear OOLD contribution; it makes the effective displacement depend on the motional occupation through $\hat{N} = \hat{a}^{\dagger}\hat{a}$, thereby distorting the phase-space trajectories and preventing simultaneous closure for all internal-state pairs. Up to phase and operator conventions, our effective Hamiltonian agrees with the leading out-of-Lamb-Dicke Hamiltonian derived in Ref.~\cite{Anikin2026} for global Mølmer–Sørensen gates: the same $\hat{N}$-dependent nonlinear force underlies both problems of OOLD mitigation for multi-level gates and GHZ-state preparation of many ions.
\subsection{A Fast, Differentiable Infidelity}
Having isolated the leading nonlinear contribution to the dynamics, we now use the effective Hamiltonian to derive a gate infidelity estimate that can be evaluated efficiently. Suppose we decompose the profiles in Equation \eqref{eqn:eff_H1} into a sequence of piecewise constant pulses, whose amplitude, frequency, and phase we leave as parameters to be optimized; that is, for pulse $n$, we may tune relative amplitude $a_n$, relative motional detuning $p_n$, and phase shift $\Delta\phi_n$, which remain constant throughout the pulse's duration. 

We now introduce ideal initial and final states, superpositions of the $|z\rangle$ internal states specified by the coefficients $c_{0}^{(z)}$ and $c_{f}^{(z)}$, respectively: $|\psi_0\rangle = \sum_{z} c^{(z)}_{0} |z\rangle \otimes |0_{\text{mot}}\rangle$ and $|\psi_{f}\rangle = \sum_{z} c_{f}^{(z)} |z\rangle \otimes |0_{\text{mot}}\rangle$. Leaving the coefficients general in this way allows the optimizer to consider qudit or logical qubit gates. $|0_{\text{mot}}\rangle$ is the motional ground state of the mode being used to drive the gate. The approximate state infidelity after $N$ pulses is given by 

\begin{align}
    \tilde{\epsilon} = 1 - |\langle \psi_{f}| \hat{U}_{\text{real}} | \psi_0\rangle|^2
    \label{inf1}
\end{align}
where
\begin{align}
    \langle \psi_{f}| \hat{U}_{\text{real}} | \psi_0 \rangle = \sum_z \left(c^{(z)}_f\right)^* c_0^{(z)} \langle 0_{\text{mot}}|\prod_n \hat{\mathcal{U}}^{(n,z)}|0_{\text{mot}}\rangle
    \label{eqn:inf_matrix_elems}
\end{align}
and $\hat{U}_{\text{real}}$ is our, potentially imperfect, realization of the ideal entangling gate operation $\hat{U}$. The pulse propagators $\hat{\mathcal{U}}^{(n,z)}$ capture both the higher-order motional evolution  as well as the geometric phases accrued on each internal state $z$ during the $n$-th pulse. For the product over $n$, later pulse propagators come from the left. Directly evaluating these propagators is generally difficult, since, beyond the Lamb-Dicke approximation, their Magnus expansions do not terminate. As in Ref.~\cite{Kirchhoff}, we find numerically that expanding to fourth order accurately describes the higher-order motional dynamics; more precisely for our optimization problem, this means that the truncation error from the Magnus expansion on $\tilde{\epsilon}$ is small, though we expand to fifth order to further reduce this truncation error. Additionally, our treatment of the higher-order motional terms must be kept more general than theirs: we cannot assume that the first Magnus term vanishes generically, since our optimizer must iteratively sample points in the parameter space where this is not true.

Computation of the nested commutator integrals at each Magnus order is very computationally expensive. We therefore express the Magnus terms through time-ordered Dyson integrals using the correspondence relations in \cite{Salzman}, whose dependence on the pulse amplitude, detuning, and phase can also be evaluated analytically while avoiding repeated matrix-matrix operations, resulting in a representation of $\tilde{\epsilon}$ that is both differentiable and efficient. Calculation of the pulse propagators, the full optimization construction, and performance benchmarks are detailed in Appendix~\ref{app:motional_matrix_elems}. This representation is the key step that makes gradient-based optimization over experimentally implementable pulse sequences practical. 

For the piecewise-constant sequences considered here, the effective Hamiltonian admits a rotating-frame transformation making it time-independent within each pulse, allowing the propagator to be evaluated exactly through matrix exponentiation. Nevertheless, we retain the Magnus formulation as a more general framework. In particular, it can be extended to  continuously shaped amplitude, frequency, and phase shift profiles, as well as Hamiltonians retaining counter-rotating terms; in these cases, the aforementioned rotating-frame simplification does not generally apply. Although we restrict this work to piecewise-constant controls and the effective (RWA) Hamiltonian, our formulation provides a starting point for these extensions.

\subsection{Optimization}

In the sections to come, we consider mitigation for logical qubit gates because these are the most affected by the OOLD error. We construct a loss function using the approximate state infidelity, parameterized by the pulse attributes: $\mathcal{L} = \tilde{\epsilon}[a_n, p_{n},\Delta\phi_n]$. The loss is minimized numerically using PyTorch \cite{PyTorch} through a two-stage optimization procedure: an initial adaptive gradient-based search using Adam \cite{Adam}, followed by refinement with a limited-memory Broyden–Fletcher–Goldfarb–Shanno (L-BFGS) optimizer \cite{LBFGS}.

\begin{figure*}
    \centering
    \includegraphics[width=1\linewidth]{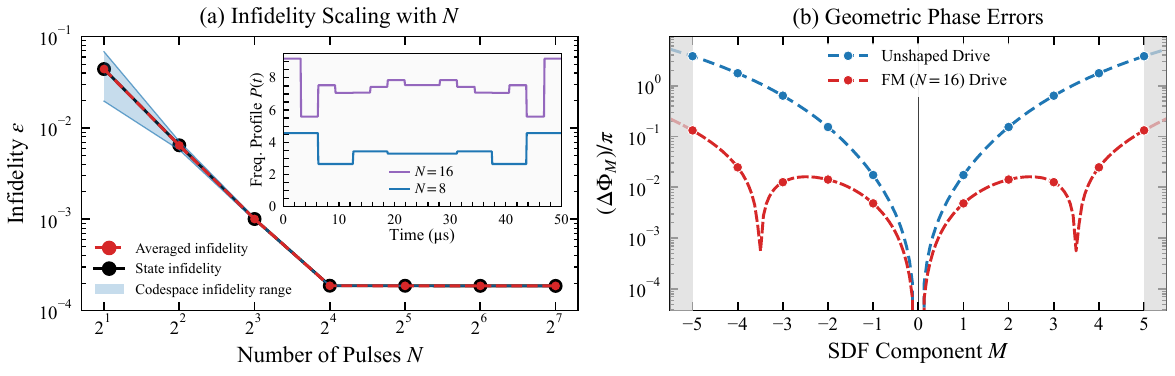}
    \caption{Numerical optimization results for the logical qubit gate. (a) QuTiP-validated state and averaged infidelities as a function of $N$ for symmetric sequences. The blue shaded region indicates the minimum and maximum infidelities among the 60 two-qubit stabilizer states used to sample the logical codespace. The infidelity floor for $N \gtrsim 16$ is caused by an effective gate time limit set by $\gamma$ settling in the optimization problem. The pulse sequences for $N = 8$ and $N = 16$ are plotted in the inset. (b) Error on the acquired geometric phase for a rectangular (unshaped) gate versus an FM ($N = 16$) gate over the range of SDF components relevant to the logical qubit gate: $|M| \leq 5$. Scatter points represent the discrete SDF components present in the logical qubit gate via $M = m_J + m_J'$.} 
    \label{fig:numerical_results}
\end{figure*}
In principle, additional terms could be appended to $\mathcal{L}$ to penalize other error sources, including technical ones, such as Raman scattering or motional heating. Moving forward, we specialize to frequency modulation (FM), optimizing the motional detuning profile $P(t)$ and a single Raman amplitude shared by all pulses, while maintaining continuous phase accumulation across frequency updates. This choice is experimentally convenient, as in our experimental control system, FM is more straightforward to implement than amplitude modulation. In the following section, we demonstrate numerically that frequency control alone provides sufficient degrees of freedom to suppress the intrinsic OOLD error.

\section{Numerical Performance of Optimized FM Sequences}
\label{sec:numerical_results}

We now evaluate the performance of the FM pulse sequences generated by the optimization procedure described above. We first use $\tilde{\epsilon}$ to generate candidate sequences, and then validate those sequences using full QuTiP simulations of the gate dynamics. This allows us to test whether the effective third-order Hamiltonian captures the dominant OOLD physics while remaining efficient enough for pulse optimization.

For a reference Rabi frequency $\Omega_{*} = 2\pi \times \SI{200}{\kilo\hertz}$ and two-ion Lamb-Dicke parameter $\eta_{*} = 0.1$, the optimizer returns an $N$-pulse profile on the nominal motional detuning, such that the instantaneous motional detuning is given by $\delta_g(t) = \nu P(t)$. The optimizer also returns a value for $\gamma = \Omega / \Omega_*$, an overall amplitude scale factor applied to all $N$ pulses. These solution sequences can be re-calibrated for drifts in the Rabi frequency from $\Omega_*$ and are robust to drifts in the Lamb-Dicke parameter from $\eta_*$ (see Appendix~\ref{app:robustness}). After specializing to symmetric pulse sequences, there are $N/2 + 1$ parameters to optimize per sequence. The scale factor $\gamma$ directly adjusts the loop areas in phase space, and can be thought of as the following transformation on the nominal gate parameters when the Rabi frequency is held fixed: $\tau_0 \rightarrow \gamma \tau_0$ and $\nu \rightarrow \nu / \gamma$. Thus, the same scaled drive can be implemented at the reference Rabi frequency $\Omega_*$ by extending the gate duration and reducing the detuning. For example, the sequence used in Figure~\ref{fig:summary_fig} has $\gamma \approx 2.7$. Figure~\ref{fig:numerical_results}a shows the logical qubit gate infidelity as a function of the number of FM pulses $N$. 

For the first scatter point at $N=2$, the optimizer's initial guess is a flat FM profile: all pulses in the sequence are set to the nominal detuning $\nu$. For each subsequent value of $N$, the previous scatter point's solution sequence is up-sampled, splitting each pulse into two equal-duration pulses with identical parameters, and used as the initial guess. When the value for $\gamma$ reaches a local minimum, a fixed gate time limit is effectively set on the optimization problem. Thus, the relative fidelity improvement saturates for sequences up-sampled from this converged solution; this occurs in Figure~\ref{fig:numerical_results}a at $N = 16$. The resulting QuTiP-validated infidelity for this sequence is $\epsilon \approx 1.9\times 10^{-4}$. After re-introducing the counter-rotating terms dropped in the RWA and performing a compensation of the drive strength, this infidelity increases slightly to $\epsilon \approx 5.0\times 10^{-4}$ (see Appendix \ref{app:hamiltonian_benchmark}). Thus, only a small number of additional control parameters is needed to correct the dominant OOLD-induced trajectory distortions. For the symmetric sequences considered here, $N=2$ corresponds to the optimally calibrated rectangular (unshaped) gate, so the reduction in infidelity with increasing $N$ directly quantifies the benefit of FM pulse shaping: the $N=16$ sequence further reduces the infidelity by approximately $230$-fold. We list the optimized parameters for the $N = 8$ and $N=16$ sequences, as well as plot their respective phase space trajectories, in Appendix~\ref{app:example_sequences}. Note that our optimization construction only considers the infidelity of a single target state via Equation~\eqref{inf1}. Thus, $\tilde{\epsilon}$ should be interpreted as a state infidelity for one input in the logical codespace. However, in Figure~\ref{fig:numerical_results}a, we show that the resulting solution sequences also suppress the average infidelity throughout the codespace, such that the averaged and state infidelity curves are almost identical. The variation in resulting infidelities in the codespace is strongly suppressed with increasing $N$, such that by $N = 4$, the maximum, minimum, and averaged infidelities are almost identical (see Appendix~\ref{subsec:inf_averaging}).

Because every $D_{5/2}$ sub-level participates in the interaction, the logical qubit gate can be viewed as a collection of two-level entangling gates between pairs of Zeeman sub-levels with varying SDF components. Each component must acquire a geometric phase $\Phi_{M} = \pi M^2 / 2$ modulo $2\pi$, so that the relative phases combine to produce the desired logical entangling operation. In Figure~\ref{fig:numerical_results}b, we plot the geometric phase error $\Delta\Phi_M$ as a function of SDF component for an unshaped drive and an FM $(N=16)$ solution sequence. For unshaped gates, the nonlinear atom-light coupling produces large geometric phase errors. For our OOLD-tailored gates, $\Delta \Phi_M$ is strongly suppressed over the range of effective force strengths relevant to the logical qubit gate. In this problem where we must accrue geometric phase $\Phi_M$ for all eleven unique values of $M$ that appear in the logical qubit gate, there are two considerations that influence the optimization: (a) severity of OOLD breakdown, which increases with $|M|$, and (b) the initial-state probability weights associated with each $M$, which decrease with $|M|$ (see Equation~\eqref{eqn:initial_state_lqg}). These competing trends explain the relative minima in Figure~\ref{fig:numerical_results}b.

\begin{figure}
    \centering
    \includegraphics[width=1\linewidth]{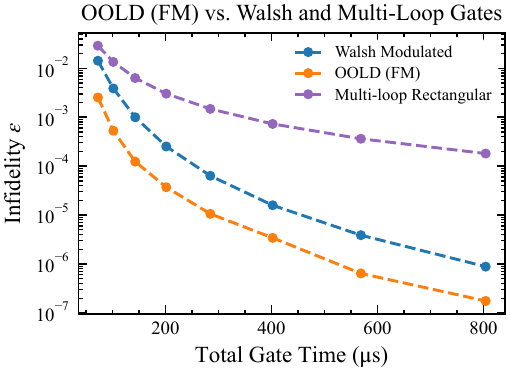}
    \caption{Duration-matched infidelity comparison between Walsh-modulated gates, multi-loop rectangular gates, and our FM sequences. The QuTiP-validated OOLD error is computed for $\eta = 0.1$ and $\Omega = 2\pi\times \SI{200}{\kilo\hertz}$. The first point in the comparison (duration-matched with Walsh-$1$) starts with $N = 16$ pulses. For each subsequent point, $N$ is increased in proportion to the new gate time, such that the duration of each pulse is roughly constant. For each Walsh and multi-loop point, we perform a compensation of the overall phase-space areas to account for the Debye-Waller reduction of the SDF.}
    \label{fig:comp_w_walsh}
\end{figure}

Collectively, these simulations show that FM pulse shaping provides enough control to correct OOLD errors. FM solution sequences suppress OOLD errors by replacing large phase-space excursions with many smaller ones, such that the ions' motional wavefunctions rarely explore nonlinearities in the optical field, while still accumulating the correct geometric phases. Thus, it is natural to compare our FM sequences with Walsh modulation and multi-loop rectangular gates. In duration-matched comparisons, we find that our FM sequences result in lower OOLD error relative to both Walsh modulation and multi-loop rectangular gates (see Figure~\ref{fig:comp_w_walsh}). The infidelity reduction over multi-loop gates increases with gate time, and reaches three orders of magnitude at approximately $\SI{800}{\micro\second}$. This directly quantifies the value of the OOLD-informed optimization beyond simply making more loops. The improvement over Walsh modulation is more modest, never exceeding an order of magnitude; it peaks at an approximately $8.1$-fold reduction relative to the Walsh-$7$ sequence. However, this modest infidelity improvement could translate into meaningful gate time reductions. For example, interpolation of the FM curve of Figure~\ref{fig:comp_w_walsh} suggests that an FM solution exists achieving the same infidelity as Walsh-$15$ that is $\sim40\%$ faster. More details about these comparisons are left in Appendix~\ref{app:comparisons}. Within the same Appendix, we demonstrate up to a $6.5$-fold infidelity reduction relative to adiabatic frequency ramping \cite{Hughes2025, Bowers2026}. These results show the benefit of an OOLD-tailored approach. Compared to an existing OOLD-tailored solution, lemniscate pulse-shaping ~\cite{Anikin2026}, we demonstrate an order-of-magnitude reduction in OOLD error for duration-matched gates with $\eta \gtrsim 0.1$ using FM ($N = 32$) sequences.\footnote{In this comparison, the FM sequence infidelities are not gate-time limited, such that sequences with $N>16$ result in an improvement over $N\leq 16$ sequences, unlike in Figure~\ref{fig:numerical_results}a.}

\begin{table}[t]
    \centering
    \begin{tabular}{l|c|c}
        \hline\hline
        Error Source & FM ($N=2$) & FM ($N=16$) \\
        \hline
        OOLD                         & $4.4\times 10^{-2}$ & $1.9\times 10^{-4}$\\
        RWA (compensated)            & $9.2\times 10^{-4}$ & $3.1\times 10^{-4}$ \\
        COM Thermal Initialization   & $5.6\times 10^{-4}$&$3.4\times 10^{-4}$ \\
        Stretch Mode (Debye-Waller)  & $8.5\times10^{-2}$& $8.5\times10^{-2}$\\
        \hline
        Total & $1.3\times 10^{-1}$ & $8.6\times 10^{-2}$ \\
        \hline\hline
    \end{tabular}
    \caption{Estimated infidelity contributions for the
    optimally calibrated unshaped ($N=2$) gate and
    the optimized FM ($N=16$) gate, with $\eta=0.1$
    and $\Omega=2\pi\times\SI{200}{\kilo\hertz}$. We use $\overline{n}_0 = 0.03$ for the COM mode thermal state, the mean value measured in an independent experiment. The total infidelity is estimated by summing the individual contributions, neglecting cross-terms between error sources.}
    \label{tab:error_budget}
\end{table}

To assess the performance of our FM sequences beyond the modeling assumptions made in deriving the effective Hamiltonian, we provide an error budget in Table~\ref{tab:error_budget} for the $N=2$ and $N=16$ gates. Accounting for counter-rotating terms (see Appendix~\ref{app:hamiltonian_benchmark}) and non-zero thermal occupation of the COM mode after state preparation, the optimized FM sequence retains an approximately $54$-fold infidelity reduction over the optimally calibrated unshaped gate. For the stretch mode, the dominant contribution is from the Debye-Waller reduction of the COM SDF (see Appendix~\ref{subsec:stretch_and_thermal}), not off-resonant excitation. Thus, to fully realize the fidelity improvements afforded by our FM sequences, adequate cooling of this spectator mode is also necessary.

Our simulations predict that a modest number of optimized frequency pulses can strongly suppress both residual displacement and geometric-phase errors across the force components of the logical qubit gate. We now test the corresponding suppression of residual motion experimentally using single-ion phase space loops.

\section{Experimental Validation}
\label{sec:experimental_results}
We experimentally validate the suppression of OOLD-induced residual motion via FM pulse shaping in two complementary single-ion measurements. First, using the states most susceptible to  OOLD effects, we demonstrate OOLD mitigation by restoring loop closure at the time predicted in the Lamb-Dicke regime. Second, we demonstrate simultaneous loop closure over the range of SDFs present in the logical qubit gate. Using a single ion allows us to isolate residual-displacement errors from errors associated with the accumulation of two-ion geometric phase and thereby directly test the predicted OOLD mitigation afforded by our FM sequences.

\begin{figure}
    \centering    \includegraphics[width=1\linewidth]{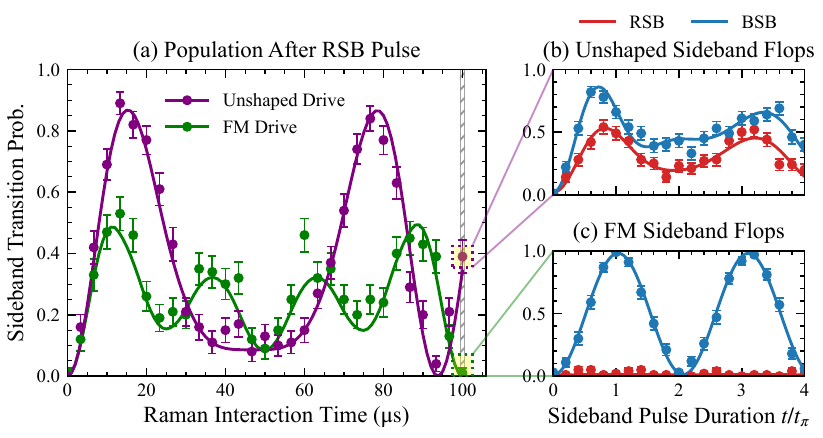}
    \caption{(a) Sideband transition probability throughout the shaped (FM) and unshaped experimental sequences; this probability is read out using a RSB pulse. The amplitude is held constant for both cases, but for the FM case, the frequency is modulated according to Table~\ref{tab:pulse_sequence_details}. The hatched bar indicates the expected closure time within the Lamb-Dicke regime. The solid curves are generated using our effective Hamiltonian model with the independently measured Raman Rabi frequency and trap frequency as inputs, without any free fitting parameters. For each drive type in (b) and (c), we scan over sideband pulse duration at the Lamb-Dicke regime-predicted closure time to measure the residual motional occupation (yellow highlighted boxes). The sideband pulse duration is in units of $t_{\pi} \approx \SI{55}{\micro\second}$: the $|n_{\text{mot}} = 0\rangle \leftrightarrow |n_{\text{mot}}=1\rangle$ $\pi$-time.}
    \label{fig:closure_shift}
\end{figure}

In the first experimental sequence, we prepare a single $^{40}$Ca$^+$ ion in the $m_J = -5/2$ sub-level, the sub-level most sensitive to OOLD effects, and in the motional ground state. This is done by first optically pumping into the $|S_{1/2}, m_J = -1/2\rangle$ sub-level; preparation into the motional ground state is achieved by Doppler-cooling the ion, followed by $\sim 50$ cycles of sideband-cooling. A carrier $\SI{729}{\nano\meter}$ pulse drives the population into the $|D_{5/2}, m_J = -5/2\rangle$ sub-level. Once the desired initial state is prepared, we drive a phase space loop by leaving the Raman interaction on for time $T$. Within the Lamb-Dicke regime, the loop should close at $T = T_0 \equiv 2\pi / \delta_g$. However, under the unshaped drive, the simulated motional occupation reaches approximately 18 quanta, yielding a peak OOLD nonlinearity parameter of $\eta^2\langle n\rangle\approx0.13$, such that OOLD effects are appreciable. Substituting a rectangular pulse with our pulse sequence should restore the phase space closure condition if OOLD effects are indeed being mitigated. Although the sequence was optimized with $\gamma=1.85$ (see Table~\ref{tab:pulse_sequence_details}), we implement it with $\gamma=1$ since loop closure is nearly independent of the overall SDF strength for our FM sequences (see Appendix~\ref{app:robustness}). This experiment therefore tests loop closure without requiring accumulation of a target geometric phase.

We validate this experimentally by first scanning over $T$, performing a motion-sensitive readout by pulsing the $\SI{729}{\nano\meter}$ red-sideband (RSB) for one $\pi$-time. This results in the sideband transition probability curves of Figure~\ref{fig:closure_shift}a, where it is clear that unlike the unshaped case, the closure condition is restored in the FM case: the RSB transition probability has been suppressed to nearly zero. To extract the actual motional occupation at $T = T_0$, we sweep the duration of the RSB pulse. The resulting transition probability curves (see Figure~\ref{fig:closure_shift}b,c) are then simultaneously fit to a coherent-state model to extract motional occupation. In this fitting model, we also account for the thermal background of the ion after initialization, such that the total residual occupation is given by $\overline{n}_{\text{tot}} = \overline{n}_0 + \overline{n}$, where $\overline{n}_0 \approx \SI{0.034 \pm 0.021}{quanta}$ is the independently measured mean motional occupation after sideband cooling. $\overline{n}$ is the mean motional occupation resulting from the Raman interaction; thus, this coherent excitation is our figure of merit for loop closure. Due to the OOLD effects, it is necessary to use the Laguerre-generalized expression for the probability of driving a red sideband to accurately describe the experimental data \cite{Joshi2019, Wineland1998}. The residual coherent motional occupation is reduced from $\overline{n} = 0.91(5)$ to $\overline{n} < 0.019$ (68\% confidence upper bound). The $68\%$ confidence intervals are generated via parametric bootstrapping, with only the upper limit reported when both the best-fit value and lower limit are zero. The uncertainty in $\overline{n}_0$ is propagated through this bootstrap and the sideband fits from which we extract $\overline{n}$. Taking the ratio of the lower confidence limit for the unshaped drive to the upper confidence limit for the FM drive yields a conservative improvement estimate of approximately $45$-fold.

A miscalibrated trap frequency could also shift the closure time. We rule this out for three reasons. First, there is good agreement between the data and simulation curves assuming only OOLD effects and zero detuning error. Second, our tailored pulse sequences successfully close the phase space loop, which would not occur for a generic detuning error. Third, we are able to calibrate the trap frequency to within a few Hz using a resonant-displacement experiment similar to the one described in Ref.~\cite{Fluhmann2019}. A $\sim\SI{10}{\micro\second}$ closure shift on a $ \SI{100}{\micro\second}$ loop requires a detuning error of order $\SI{1}{\kilo\hertz}$; thus, the closure shift is not due to a detuning error. 

\begin{figure*}
    \centering
    \includegraphics[width=1\linewidth]{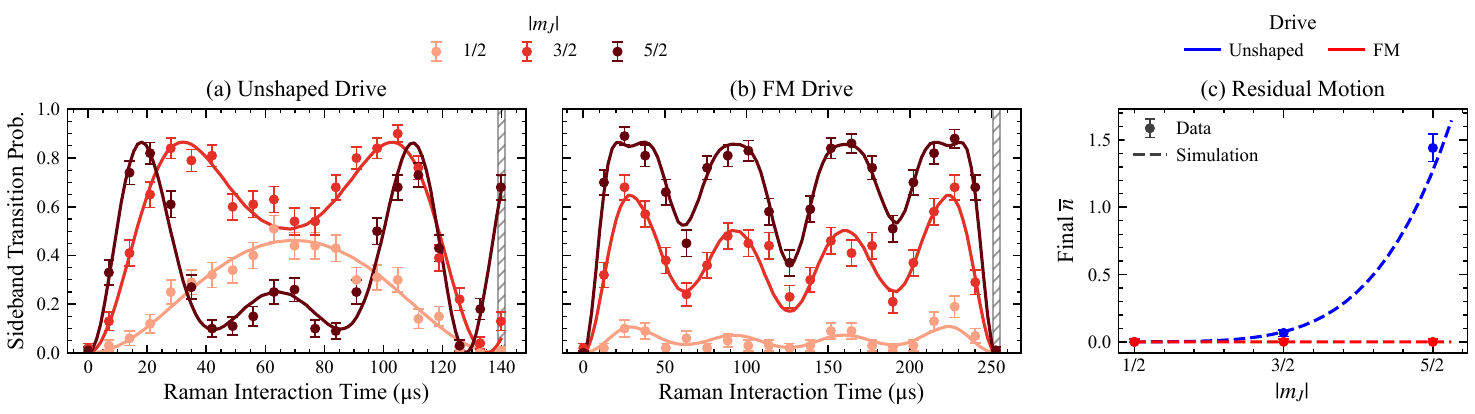}
    \caption{(a) Due to OOLD effects, phase space loops for various $|m_J|$ values will not generally simultaneously close at the nominal rectangular (unshaped) gate time and detuning. (b) Upon application of an FM ($N=16$) sequence, all three loops under consideration are simultaneously closed, exchanging increased interaction time for closure. Expected closure times are denoted with the hatched bars. (c) Measured values for $\overline{n}$ with and without applying our FM pulse sequences for various $|m_J|$. The dashed curves are the parameter-free model predictions.}
    \label{fig:joint_closure}
\end{figure*}

One might try to avoid these OOLD errors when performing a gate on the $m_J = \pm 5/2$ states, for example, by recalibrating the interaction time appropriately (in the case of Figure~\ref{fig:closure_shift}a, stopping the interaction about $\SI{10}{\micro\second}$ earlier). This, however, is insufficient for our multi-level gate setting, where ensuring closure of the $\pm 5/2$ loops sacrifices closure of the other loops. This point is illustrated in Figure~\ref{fig:joint_closure}a, where an unshaped drive is used to drive three loops in phase space across a range of SDFs. These three loops will not in general close simultaneously, but our FM solution sequences have been numerically optimized for this task.

In this second set of experiments, we demonstrate that an FM solution sequence jointly closes several single-ion phase space loops. The gate time and detuning are chosen such that these loops are the same size as those in the logical qubit gate, compensating for the factor of $\sqrt{2}$ on the SDF from using just one ion\footnote{The $m_J$ quantum numbers add, doubling the SDF, but the two-ion Lamb-Dicke parameter suppresses this scaling by a factor of $\sqrt{2}$.}. To ensure that the single-ion experiment probes a comparable degree of OOLD nonlinearity to the logical qubit gate, we generate the FM sequences (listed in Table~\ref{tab:pulse_sequence_details}) using the measured single-ion Lamb-Dicke parameter as the input to our two-ion gate optimization problem. Together with the matching of phase-space trajectories, this reproduces the relevant nonlinear scaling. For the unshaped $|m_J|=5/2$ trajectory, the simulated motional occupation reaches approximately $21$ quanta, yielding a peak OOLD nonlinearity parameter of $\eta^2\langle n\rangle \approx 0.14$, compared with $0.25$ for the two-ion logical qubit gate studied numerically in Section~\ref{sec:numerical_results}. Thus, these loops serve as proxies for those in the full logical qubit gate experiment, albeit in a less nonlinear regime. As with the previous experiment, we extract $\overline{n}$ from sideband-spectroscopy curves fit to a coherent state model and produce $68\%$ confidence intervals via bootstrapping; the resulting measured values for $\overline{n}$, with and without OOLD mitigation, are plotted in Figure~\ref{fig:joint_closure}c. For the $|m_J| = 1/2$ loop, the predicted improvement is smaller than our experimental uncertainty and therefore cannot be resolved. However, for the $|m_J|=3/2$ loop, the residual motional occupation is reduced from $\overline{n}=6.7^{+2.2}_{-2.8}\times10^{-2}$ to $\overline{n}<0.022$, a conservative $\sim 2$-fold improvement. And for the $|m_J| = 5/2$ loop, it is reduced from $\overline{n} = 1.44(10)$ to $\overline{n} < 0.021$, a conservative $\sim 64$-fold improvement. 

The simulation curves have no free parameters: they are generated using the trap frequency and Rabi frequency measured prior to our experimental procedure. These data are used to simulate the effective Hamiltonian where only the leading order OOLD term is included in the error model; optical and motional decoherence effects are not included. From the simulated motional dynamics, we extract the peak values of $\eta^2\langle n \rangle$ reported for both experiments. The measured data agree closely with this model's predictions, demonstrating that our effective Hamiltonian accurately describes the closure dynamics. Moreover, our FM sequences optimized against its evolution simultaneously suppress OOLD-induced residual motion over the range of SDFs relevant to the logical qubit gate. More experimental details, such as the measured frequencies and pulse sequences used, can be found in Appendix~\ref{app:experimental_details}. Having established this single-ion validation, we conclude by discussing the limitations of our measurements and how the optimization framework can be extended to include other experimental error sources.

\section{Conclusion and Outlook}
\label{sec:discussion}
In this work, we have introduced an efficient optimization scheme for designing piecewise-constant gate pulses that explicitly accounts for out-of-Lamb-Dicke (OOLD) errors. Such mitigation is particularly important for multi-level gates, especially the logical qubit gate, for which the variation in SDF across the participating states can otherwise produce substantial residual spin-motion entanglement.

Specializing to FM pulse sequences, we numerically demonstrated an approximately $230$-fold infidelity reduction over the optimally calibrated unshaped logical qubit gate using only $16$ pulses. We showed that this improvement holds throughout the logical codespace, despite only explicitly optimizing against one state infidelity. By replacing large motional excursions with smaller, optimally tailored ones, our method is able to achieve lower infidelities than established methods: Walsh modulation, multi-loop rectangular gates, and adiabatic ramping, over the parameter range considered. Compared to the OOLD-informed lemniscate pulse-shaping, we achieve order-of-magnitude lower infidelities over part of the parameter range. We also performed experiments on single ions, demonstrating restoration of the Lamb-Dicke-regime prediction for phase space loop closure as well as simultaneous loop closure over the range of SDFs relevant to the logical qubit gate.

Future work will implement two-ion multi-level entangling gates using these sequences. Implementing these gates requires addressing other error sources in addition to OOLD errors, such as motional decoherence, Raman scattering, and imperfect state preparation and measurement; these error sources are described in detail in Ref.~\cite{debry2026}. While those error sources can in principle be mitigated through technical improvements to the apparatus, such improvements cannot eliminate OOLD errors. Our numerical results demonstrate that optimized pulse shaping can substantially suppress these errors in multi-level gates, while our single-ion experiments validate the corresponding improvement in phase-space trajectory closure. To test the geometric phase component of our FM sequences, a natural next step is to perform single-ion Ramsey interferometry between Zeeman sub-levels with different SDFs to measure their differential geometric phase.

More broadly, this work could be extended to incorporate models of technical error sources directly into the loss function $\mathcal{L}$. For example, Raman scattering could be penalized by adding a contribution that increases with integrated pulse area. A more sophisticated error model could be used for designing fast multi-level gates. As the gate duration approaches the trap period, the fidelity becomes increasingly sensitive to the initial optical phase of the Raman fields. Shot-to-shot fluctuations of this phase can therefore degrade the average gate fidelity. Pulse sequences robust to both OOLD errors and this unknown initial optical phase could be obtained by augmenting our loss function with the phase-sensitive infidelity derived in Ref.~\cite{steane2014}. This extension would provide a framework for optimizing fast multi-level gates, which may be interesting in their own right for scaling QIP architectures. Incorporating experimentally relevant noise mechanisms into the optimization problem could provide a route toward high-fidelity multi-level gates tailored not only with respect to the OOLD error, but also to each experimental setup and its dominant error sources.

\begin{acknowledgements}
DISTRIBUTION STATEMENT A. Approved for public release. Distribution is unlimited. This material is based upon work supported by the U.S. Army Research Office through grant W911NF-24-1-0379 and by the Under Secretary of War for Research and Engineering under Air Force Contract No. FA8702-15-D-0001 or FA8702-25-D-B002. Support is also acknowledged from the U.S. Department of Energy, Office of Science, National Quantum Information Science Research Centers, Quantum Systems Accelerator (Award No. DE-SCL0000121). ILC acknowledges support in part by the NSF Center for Ultracold Atoms. Any opinions, findings, conclusions or recommendations expressed in this material are those of the author(s) and do not necessarily reflect the views of the Department of Energy and Under Secretary of War for Research and Engineering.
\end{acknowledgements}

\section*{Code and Data Availability}
The numerical simulations, optimizations, analyses, and experimental data supporting the findings of this study are publicly available on Zenodo~\cite{zenodo}.

\section*{Author contributions}
AVM and KD conceived of the work. AVM performed the experiments, with assistance from KD and AP. AVM performed the numerics and theory, with assistance from KD. CDB, ILC, JC, and RM supervised the work. All authors reviewed the manuscript. The authors declare no competing interests.
\bibliographystyle{apsrev4-2}
\bibliography{refs}


\clearpage
\onecolumngrid

\makeatletter
\let\set@footnotewidth\set@footnotewidth@one
\let\compose@footnotes\compose@footnotes@one
\makeatother

\appendix
\section{The Effective Hamiltonian Model}

\label{app:eff_hamiltonian_derivation}
\subsection{Deriving the Effective Hamiltonian}
\begin{figure}[H]
    \centering
    \includegraphics[width=0.5\linewidth]{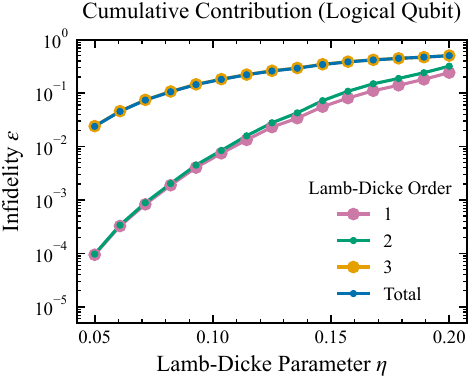}
    \caption{For the logical qubit gate, we consider the infidelity as we retain more expansion terms in $\hat{D}(\beta)$ and plot their cumulative contribution, numerically verifying that the third-order terms dominate the infidelity.}
    \label{fig:error_decomp}
\end{figure}

In Section~\ref{sec:oold_optimized}, we argued that the leading OOLD corrections arise from the third-order terms in $\hat{D}(\beta)$. We confirm the validity of this argument numerically over a range of $\eta$ by considering the gate most susceptible to the OOLD errors, the logical qubit gate, and decomposing its infidelity by order in $\eta$. Figure~\ref{fig:error_decomp} shows the cumulative contribution of these orders to the infidelity. We do not yet take the RWA in these simulations, which is why the first-order expansion of the gate (pink curve) has a non-zero infidelity.  
These simulations show that including only up to the third-order terms results in approximately the same infidelity as retaining the entire displacement operator $\hat{D}(\beta)$. For small enough $\eta$, the second-order terms do not contribute appreciably. In addition to these scaling and off-resonance arguments, we made use of the RWA at each order of $\eta$ to arrive at the effective Hamiltonian. The goal of this Appendix is to make these arguments mathematically concrete; their validity is discussed in Appendix~\ref{app:hamiltonian_benchmark}. We begin with the full interaction Hamiltonian in Equation $\eqref{eqn:int_hamiltonian}$, rewritten here for convenience in terms of the two-ion internal state index $z$:

\begin{align}
        H_I = \frac{\Omega_z}{2} |z\rangle\langle z| \otimes D\left(\beta(t)\right) \chi(t) + \text{h.c.}
        \label{eqn:int_hamiltonian_appendix}
\end{align}
where the sum over $z$ is implied, $\chi(t) = e^{i(\Delta\phi_0 - \delta t)}$, and $\beta(t) = i\eta e^{i\omega_{\text{COM}}t}$. Explicitly expanding and truncating $H_I$ to third order results in 

\begingroup
\small
\begin{align}
    H_I \approx \frac{\Omega_z}{2}|z\rangle\langle z| \chi \biggl[ \mathds{1} &+ \beta \hat{a}^{\dagger} - \beta^{*}  \hat{a} \\
    &+ \frac{1}{2}\beta^2 (\hat{a}^{\dagger})^2 + \frac{1}{2} (\beta^{*})^2 \hat{a}^2 - \frac{1}{2} \beta \beta^*  - \beta\beta^* \hat{a}^{\dagger}\hat{a} \nonumber\\
    &+\frac{1}{6} \beta^3  (\hat{a}^{\dagger})^3 + \frac{1}{6} \beta (\beta^*)^2 \hat{a}^2 \hat{a}^{\dagger} - \frac{1}{6} \beta^2 \beta^*  \hat{a}^{\dagger} - \frac{1}{3}\beta^2 \beta^*  \hat{a}^{\dagger} \hat{a} \hat{a}^{\dagger}\nonumber\\
    &-\frac{1}{6}\beta^2 \beta^* (\hat{a}^{\dagger})^2 \hat{a} -\frac{1}{6}(\beta^*)^3  \hat{a}^3 + \frac{1}{6}\beta (\beta^*)^2 \hat{a} + \frac{1}{3} \beta (\beta^*)^2 \hat{a}^{\dagger} \hat{a}^2
    \biggr] + \text{h.c.}\nonumber
\end{align}
\endgroup

The zeroth-order identity term produces a light shift that can be calibrated away experimentally \cite{steane2014}, and we neglect it moving forward. A representative time-dependent coefficient can be written as 
\begin{align}
    C(t) = \chi \beta^{r} (\beta^{*})^s = (i\eta)^r (-i\eta)^{s}\exp\{i(\Delta\phi_0 + [(r-s)\omega_{\text{COM}} - \delta]t)\}
    \label{eqn:rep_time}
\end{align}
where $r$ and $s$ are just generic integer exponents on $\beta$ and $\beta^{*}$, respectively, and $l = r+s$ is the order in $\eta$. Under the RWA, we neglect counter-rotating terms that constructively add with $\delta$, so terms for which $r<s$. Thus, we can further approximate the truncated Hamiltonian as:
\begingroup
\small
\begin{align}
    H_I \approx \frac{\Omega_z}{2}|z\rangle\langle z| \chi \biggl[&\beta \hat{a}^{\dagger}  \\
    &+ \frac{1}{2}\beta^2  (\hat{a}^{\dagger})^2  - \frac{1}{2} \beta \beta^*  - \beta\beta^*  \hat{a}^{\dagger}\hat{a} \nonumber\\
    &+\frac{1}{6} \beta^3  (\hat{a}^{\dagger})^3  - \frac{1}{6} \beta^2 \beta^*  \hat{a}^{\dagger} - \frac{1}{3}\beta^2 \beta^*  \hat{a}^{\dagger} \hat{a} \hat{a}^{\dagger}\nonumber\\
    &-\frac{1}{6}\beta^2 \beta^*  (\hat{a}^{\dagger})^2 \hat{a}
    \biggr] + \text{h.c.} \nonumber
\end{align}
\endgroup
 We learned numerically that second order $\hat{D}(\beta)$ terms contribute negligibly. To see why this is true, note that the terms proportional to $\beta \beta^*$ rotate at frequency $\delta$ (order MHz), much faster than the first-order terms rotating at $\delta - \omega_{\text{COM}}$ (order kHz). Similarly, because we assume $\delta \sim \omega_{\text{COM}}$, the term proportional to $\beta^2$ also rotates at frequency $\sim \delta$, and the term proportional to $\beta^3$ rotates at frequency $\sim 2\delta$. So, under the same argument, we may neglect these terms as well, resulting in the final effective Hamiltonian:

\begin{align}
    H_I \approx \tilde{H}_I \equiv \frac{\Omega_z}{2}|z\rangle\langle z|  \chi \biggl[ \beta \hat{a}^{\dagger} - \frac{1}{6} \beta^2 \beta^*  \hat{a}^{\dagger} - \frac{1}{3}\beta^2 \beta^*  \hat{N} \hat{a}^{\dagger}-\frac{1}{6}\beta^2 \beta^*  \hat{a}^{\dagger} \hat{N}
    \biggr] + \text{h.c.}
\end{align}
After some manipulation, and allowing for shaping of the laser pulse parameters, we may write the effective Hamiltonian as in Equations \eqref{eqn:eff_H1} and \eqref{eqn:eff_H2}. We have made somewhat aggressive use of the RWA, essentially neglecting terms in \eqref{eqn:rep_time} for which $r-s \neq 1$. Indeed, solution pulse sequences for this effective Hamiltonian must be slightly modified to correct for this. The effective Hamiltonian derived in this section provides the starting point for the fifth-order Magnus construction developed in Appendix~\ref{app:motional_matrix_elems}. Appendix~\ref{app:hamiltonian_benchmark} subsequently benchmarks the effective description against the full interaction and quantifies corrections associated with the RWA. In the remainder of this Appendix, we quantify the additional modeling error associated with other approximations in the derivation.

\subsection{Stretch Mode and Thermal Motion}
\label{subsec:stretch_and_thermal}
In this work, we assume only the COM motional mode is excited, such that the effective Hamiltonian need only consider the force components that go as $m_J + m_{J}'$. However, the stretch mode also weakly drives force components that go as $m_J - m_{J}'$. Thus, we begin by quantifying the infidelity contribution due to off-resonant excitation of the stretch mode. After Doppler cooling, we measure typical motional occupations of $\overline{n}_0 \approx 10$ quanta, using the convention from Section~\ref{sec:experimental_results}, for the COM mode. This is then driven close to zero via sideband cooling (SBC). For this estimate, let us assume that the COM mode is prepared into exactly $|0_{\text{mot}}\rangle$.  If SBC is not performed on the stretch mode, then that mode is left with $\overline{n}_0 \approx 10/\sqrt{3}$ quanta of motional excitation. To isolate the effect of this motional population in the stretch mode, we introduce a second motional mode into our simulations and initialize the stretch mode into a definite Fock state. We then perform a thermal average over the resulting logical gate infidelities ($\eta = 0.1$, $\Omega = 2\pi\times \SI{200}{\kilo\hertz}$) for an otherwise ideal unshaped gate (within the RWA and Lamb-Dicke approximation), estimating an infidelity contribution of order $10^{-4}$. Because our FM gates detune further from the COM mode on average, this contribution can be made even smaller by setting the Raman drive to be red-detuned from the COM sideband.

In addition to off-resonant excitation, we consider how the stretch mode couples to the COM mode and alters its SDF. Thermal occupation of the stretch mode modifies the effective COM SDF through the Debye–Waller factor, producing occupation-dependent geometric phases. For a fixed stretch-mode Fock occupation $n_s$, the COM SDF is multiplied by the diagonal matrix element of the stretch-mode displacement operator,
\begin{align}
    f_{n_s}=\langle n_s|\hat D_s(i\eta_s)|n_s\rangle
=e^{-\eta_s^2/2}L_{n_s}(\eta_s^2)
\end{align}
for Laguerre polynomial $L_{n_s}$. Assuming that the mean Debye-Waller reduction of the COM SDF is compensated through calibration, analogous to the compensation performed for Walsh-modulated gates in Appendix~\ref{subsec:loopties}, the geometric phase accumulated by each internal-state component within the first-order COM Lamb-Dicke approximation scales as $\Phi_M(n_s)=(f_{n_s}/\langle f_{n_s}\rangle_{\mathrm{th}})^2\Phi_M$, where $\langle f_{n_s}\rangle_{\mathrm{th}}$ denotes the thermally averaged Debye-Waller factor. The remaining infidelity arises from fluctuations in the SDF strength about its calibrated value. Within this approximation, the geometric phase scales quadratically with the overall SDF strength, regardless of the FM profile used. Since the FM ($N = 2$) gate, the optimally calibrated unshaped gate, and the FM ($N = 16$) gate target the same geometric phases, the resulting infidelity contribution is independent of $N$. We therefore report the same stretch-mode contribution for both sequences in Table I. This estimate neglects coupling between fluctuations in the SDF strength and the nonlinear COM dynamics. We evaluate the resulting logical gate infidelity for each $n_s$ and perform a thermal average with $\overline{n}_0 = 10/\sqrt{3}$ for the stretch mode using the Lamb-Dicke parameter as before. This procedure yields an infidelity contribution of $\epsilon = 8.5 \times 10^{-2}$. These results suggest that it is the thermal spectator-mode occupation, rather than direct excitation, that is the dominant stretch-mode contribution. Thus, for the effective Hamiltonian model to remain accurate, and to realize our FM gates to high fidelity, the stretch mode must be cooled.

In practice, the COM mode is not perfectly cooled to the motional ground state, as we have assumed so far. To quantify the error associated with this approximation, we return to our purely COM mode model. The question is whether our solution sequences still return high-fidelity logical gate solutions even when the ions are initialized into a thermal state. We consider the FM ($N = 16$) sequence from Figure~\ref{fig:numerical_results}a ($\eta = 0.1$, corresponding to $\omega_{\text{COM}}\approx 2\pi\times \SI{0.68}{\mega\hertz}$) acting on ions whose COM mode is cooled to $\overline{n}_0 = 0.03$, the independently measured value from Section~\ref{sec:experimental_results}. After thermal averaging, the resulting QuTiP-validated infidelity is $\epsilon = 5.3\times 10^{-4}$, compared to the infidelity from perfect ground-state initialization of $\epsilon = 1.9\times 10^{-4}$. Repeating this procedure for the optimally calibrated unshaped gate ($N=2$), we obtain $\epsilon = 4.5\times 10^{-2}$, compared to the original $\epsilon = 4.4 \times 10^{-2}$. While our solution sequences are relatively robust to the COM's thermal state, future extensions to this work could augment Equation~\eqref{eqn:inf_matrix_elems} to replace $|0_{\text{mot}}\rangle$ with an ensemble average over Fock states in the optimization problem.

\section{Efficiently Computing the Pulse Propagators and Gate Infidelity}
\label{app:motional_matrix_elems}
\subsection{Computation}
Because the Hamiltonian $H_I$ is diagonal in the internal-state basis, the full entangling gate propagator can be written in the form $\hat{V} = \sum_z |z\rangle\langle z| \otimes \text{ } \hat{\mathcal{U}}^{(z)}$ where $\hat{\mathcal{U}}^{(z)}$ describes the phase-space evolution associated with internal state $|z\rangle$. Typically, $\hat{\mathcal{U}}^{(z)}$ is computed using a Magnus expansion, 

\begin{align}
    \hat{\mathcal{U}}^{(z)} = \exp\left[{-i\Sigma_{k = 1}^{\infty} \hat{Z}_k(t)}\right]
    \label{eq:magnus_expansion}
\end{align}
where the first few terms, for some time-dependent Hamiltonian $H$, are given by 

\begingroup
\small
\begin{align}
    \hat{Z}_1 = \int^{t}_0 dt_1 H(t_1)
\end{align}
\begin{align}
    \hat{Z}_2 =- \frac{i}{2} \int_{0}^{t} dt_1 \int_{0}^{t_1} dt_2 \left[H(t_1), H(t_2)\right]
\end{align}
\begin{align}
    \hat{Z}_3 = - \frac{1}{6} \int_0^{t} dt_1 \int_{0}^{t_1}dt_2 \int_{0}^{t_2} dt_3 \left\{\left[\left[H(t_1), H(t_2)\right], H(t_3)\right] + \left[H(t_1), \left[ H(t_2), H(t_3)\right]\right]\right\}
\end{align}
\endgroup
When $\hat{D}(\beta)$ is truncated to first order under the Lamb-Dicke approximation, $[H(t_1), H(t_2)]$ is a c-number and the entire expansion terminates to second order ($k=2$). In this case, $\hat{\mathcal{U}}^{(z)} = \hat{D}(\alpha_z(t))e^{-i\Phi_z(t)}$, where $\alpha_z(t)$ is a coherent state parameter that carves out circles in phase space in the rotating frame and $\Phi_z(t)$ is the two-ion-state-dependent geometric phase\footnote{This is equivalent to $\Phi_M$ used in the main text via the indexing convention in Section~\ref{sec:oold_optimized}.} \cite{Schafer2018, steane2014}:

\begin{align}
    \alpha_z(t) = \frac{\eta\Omega_z}{\delta_g} e^{i\Delta\phi_0}e^{-i\delta_g t/2} \sin(\delta_g t/2)
    \label{eqn:circle_fn_steane}
\end{align}
\begin{align}
    \Phi_z(t) = \left(\frac{\eta\Omega_z}{2\delta_g}\right)^2\left[\delta_g t - \sin(\delta_g t)\right]
\end{align}
For effective Hamiltonian $\tilde{H}_I$, however, the third-order OOLD terms introduce nonlinear spin-motion dynamics, so the Magnus expansion no longer terminates at second order. The piecewise-constant frequency profiles considered here admit a rotating-frame transformation of $\tilde{H}_I$, simplifying its time evolution to direct matrix exponentiation. We nevertheless retain the Magnus formulation because it provides a systematic approximation applicable to more general time-dependent Hamiltonians, including control profiles for which this simplification does not hold. 

Moving forward, we consider the effective Hamiltonian derived in Appendix~\ref{app:eff_hamiltonian_derivation}. Its associated effective unitary, after the gate has been partitioned into $N$ successive pulses, is

\begin{align}
    \hat{U}_{\text{real}} = \prod_{n = 1}^{N} \hat{V}^{(n)}[a_n, p_n, \Delta\phi_n]
\end{align}
where, in the product over $n$, later pulses come in from the left. For each pulse's $\hat{V}^{(n)}$, the motional part of the evolution must be computed via Magnus expansion:
\begin{align}
    \hat{V}^{(n)}[a_n, p_n, \Delta\phi_n] &=\sum_z |z\rangle\langle z| \otimes \text{ } \hat{\mathcal{U}}^{(n, z)}
\end{align}
where $\hat{\mathcal{U}}^{(n, z)} = \exp\left[{-i \sum_k \hat{Z}_k^{(n,z)}}\right]$. Now let us assume that the ions are initialized to the idealized state $|\psi_0\rangle = \sum_z c_0^{(z)}|z\rangle\otimes |0_{\text{mot}}\rangle$; that is, the ions start exactly in their motional ground state. The initial state coefficients $c_0^{(z)}$ are different depending on the multi-level gate. For qudit entanglement, $c_0^{(z)} = 1/6$ (an equal superposition over $D_{5/2}$ sub-levels) and for logical qubit gates, 

\begin{align}
    c_0^{(z)} = \left[\frac{1}{4\sqrt{2}}\begin{pmatrix}
        1 & \sqrt{5} & \sqrt{10} & \sqrt{10} & \sqrt{5} & 1
    \end{pmatrix}\right]^{\otimes 2}_z
    \label{eqn:initial_state_lqg}
\end{align}
This corresponds to initialization into the two-ion internal state $|1_L\rangle|1_L\rangle$. We define the ideal final state of the form $|\psi_f\rangle = \sum_z c_f^{(z)} |z\rangle \otimes |0_{\text{mot}}\rangle$ which must also be in the motional ground state, since our target ideal geometric phase gate leaves the motional state unchanged after the interaction. For both qudit and logical qubit entanglement, $c_f^{(z)} = \exp(-i\theta M_z^2 / 2) c_0^{(z)}$, where $M_z = (5/2 - z_1) + (5/2-z_2)$ using the two-ion index enumeration described in Section~\ref{sec:oold_optimized}. The target coefficients \(c_f^{(z)}\) are held fixed when evaluating the infidelity. We do not optimize over additional single-ion rotations \(e^{-i\phi_1\hat{J}_z}\otimes e^{-i\phi_2\hat{J}_z}\), so residual single-ion phases contribute to the reported infidelity, although such phases can in principle be corrected experimentally. With these ideal initial and final states, we may write the infidelity after an $N$-pulse gate as 

\begin{align}
    \tilde{\epsilon} = 1 - |\langle \psi_{f}| \hat{U}_{\text{real}} | \psi_0\rangle|^2
\end{align}
where
\begin{align}
    \langle \psi_{f}| \hat{U}_{\text{real}} | \psi_0 \rangle = \sum_z \left(c_f^{(z)}\right)^* c_0^{(z)}\langle 0_{\text{mot}}|\prod_n \hat{\mathcal{U}}^{(n,z)}|0_{\text{mot}}\rangle
    \label{eqn:appendix_inf_matrix_elems}
\end{align}
The challenge is to compute the matrix elements in Equation \eqref{eqn:inf_matrix_elems} efficiently enough for numerical optimization. To do so, we leverage known results relating the $k$th Magnus expansion term to Dyson expansion terms. Unlike in \cite{Kirchhoff}, we do not assume that $\hat{Z}_1^{(n, z)} = 0$ generically, precisely because we are interested in mitigating the errors that arise when this is not true. Instead, we use the full Magnus-Dyson relations from \cite{Salzman}:
\begingroup
\small
\begin{equation}
\begin{cases}
& \hat{Z}_1 = i\hat{P}_1\\
& \hat{Z}_2 = i(\hat{P}_2  - \frac{1}{2} \hat{P}_1^2)\\
& \hat{Z}_3 = i[\hat{P}_3 - \frac{1}{2}(\hat{P}_2 \hat{P}_1 + \hat{P}_1 \hat{P}_2) + \frac{1}{3} \hat{P}_1^3]\\
& \hat{Z}_4 = i\left[\hat{P}_4 - \frac{1}{2}(\hat{P}_3 \hat{P}_1 + \hat{P}_1 \hat{P}_3 + \hat{P}_2^2) + \frac{1}{3}(\hat{P}_2 \hat{P}_1^2 + \hat{P}_1 \hat{P}_2 \hat{P}_1 + \hat{P}_1^2 \hat{P}_2) - \frac{1}{4} \hat{P}_1^4\right] \\
& \hat{Z}_5 = i[\hat{P}_5 - \frac{1}{2} (\hat{P}_4 \hat{P}_1 + \hat{P}_1 \hat{P}_4 + \hat{P}_2 \hat{P}_3 + \hat{P}_3 \hat{P}_2)\\ & +\frac{1}{3} (\hat{P}_1^2 \hat{P}_3 + \hat{P}_1 \hat{P}_3 \hat{P}_1 + \hat{P}_3 \hat{P}_1^2 + \hat{P}_2^2 \hat{P}_1 + \hat{P}_2 \hat{P}_1 \hat{P}_2 + \hat{P}_1 \hat{P}_2^2)\\ & - \frac{1}{4} (\hat{P}_1^3 \hat{P}_2 + \hat{P}_1^2 \hat{P}_2 \hat{P}_1 + \hat{P}_1 \hat{P}_2 \hat{P}_1^2 + \hat{P}_2 \hat{P}_1^3) + \frac{1}{5} \hat{P}_1^5]
\end{cases}
\end{equation}
\endgroup
where \cite{Sakurai1994}
\begin{align}
    \hat{P}_k(\tau) = \left(-i \right)^k \int_{0}^{\tau} dt_1 \cdots \int_{0}^{t_{k-1}} dt_k \tilde{H}_I(t_1) \cdots \tilde{H}_I(t_k)
\end{align}
This approach allows us to solve for the infidelity at any Raman interaction time $\tau$ during the gate evolution, not just at the end when spin and motion \textit{should} be disentangled (but may not be). The matrix elements are computed to fifth order in the Magnus expansion, which involves computing up to the fifth Dyson term $\hat{P}_5(\tau)$. The advantage of this method is that computation of nested Dyson integrals can be made more efficient than integrating over nested commutators. Additionally, we can leverage the guaranteed unitarity of the Magnus expansion at any order. For piecewise-constant sequences, we evaluate
the propagator separately over each pulse and obtain the full evolution by multiplying the pulse propagators in chronological order. We denote the beginning of the $n$th pulse by $t_n$ and take a common pulse duration $\Delta t = t_{n+1}-t_n$. Throughout, $\tau$ denotes the elapsed Raman interaction time, measured from the beginning of the full sequence. The corresponding Dyson terms are
\begin{equation}
\hat{P}_k^{(n,z)}(\tau)
=
(-i)^k
\int_{t_n}^{\tau} ds_1
\int_{t_n}^{s_1} ds_2
\cdots
\int_{t_n}^{s_{k-1}} ds_k\,
\tilde{H}_I^{(n,z)}(s_1)\cdots \tilde{H}_I^{(n,z)}(s_k),
\label{eq:segment_dyson}
\end{equation}
where $t_n\leq\tau\leq t_{n+1}$. For frequency modulation, we must consider the phase accumulated during preceding pulses. We therefore define the quantity
\begin{align}
\varphi_n(\tau)
=
\delta_g\Delta t
\sum_{j=1}^{n-1}p_j
+
p_n\delta_g(\tau-t_n),
\label{eq:accumulated_phase}
\end{align}
where $p_n\delta_g$ is the motional detuning during the $n$th pulse. This definition ensures continuous phase accumulation across frequency updates. The first-order contribution is given by
\begin{align}
\hat{P}_1^{(n,z)}(\tau) &= -i\int_{t_n}^{\tau}ds_1 \tilde{H}_I^{(n,z)}(s_1)\\
&= -ia_n \left(I_o^{(n)}\hat{O}_z e^{i\Delta\phi_n} + I_+^{(n)}\hat{O}_z^\dagger e^{-i\Delta\phi_n}
\right)
\label{eq:dyson_first_expanded}
\end{align}
where
\begin{align}
I_o^{(n)}(\tau)
=
\left(I_+^{(n)}(\tau)\right)^*
=
\int_{t_n}^{\tau}ds_1\,
e^{-i\varphi_n(s_1)}.
\label{eq:Io}
\end{align}
It is only at this level of abstraction that the pulse parameters $a_n$, $p_n$, and $\Delta\phi_n$ enter the optimization problem. For the second-order contribution, we have
\begin{align}
\hat{P}_2^{(n,z)}(\tau)
=
(-ia_n)^2\Big(
&I_{oo}^{(n)}\hat{O}_z\hat{O}_z
e^{2i\Delta\phi_n}
+I_{o+}^{(n)}\hat{O}_z\hat{O}_z^\dagger
+I_{+o}^{(n)}\hat{O}_z^\dagger\hat{O}_z
+I_{++}^{(n)}\hat{O}_z^\dagger\hat{O}_z^\dagger
e^{-2i\Delta\phi_n}
\Big),
\label{eq:dyson_second}
\end{align}
where
\begin{align}
I_{oo}^{(n)}(\tau)
=
\left(I_{++}^{(n)}(\tau)\right)^*
=
\int_{t_n}^{\tau}ds_1\,
e^{-i\varphi_n(s_1)}
\int_{t_n}^{s_1}ds_2\,
e^{-i\varphi_n(s_2)},
\label{eq:Ioo}
\end{align}
\begin{align}
I_{o+}^{(n)}(\tau)
=
\left(I_{+o}^{(n)}(\tau)\right)^*
=
\int_{t_n}^{\tau}ds_1\,
e^{-i\varphi_n(s_1)}
\int_{t_n}^{s_1}ds_2\,
e^{+i\varphi_n(s_2)}.
\label{eq:Io+}
\end{align}
The higher order integrals follow an analogous pattern and conjugation relations, making their numerical implementation straightforward and easily extensible to arbitrary Magnus order. With $\hat{V}^{(n)}$ completely specified analytically in terms of our pulse parameters, we may now construct the final unitary, compute a final state, and use the resulting infidelity as part of a cost function to be minimized numerically using gradient-based optimization.

\subsection{Performance Benchmark}

\begin{figure}[H]
    \centering
    \includegraphics[width=1\linewidth]{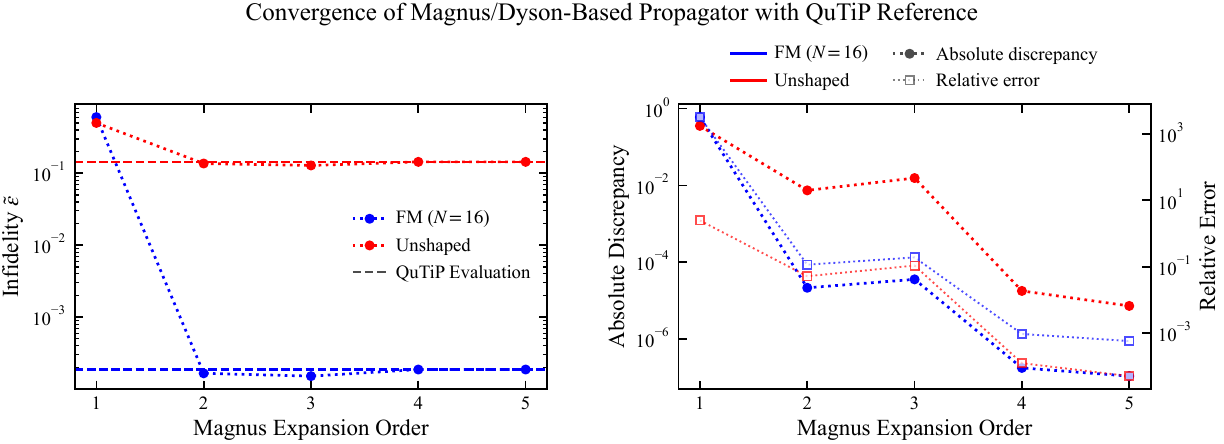}
    \caption{Convergence of logical qubit gate infidelity using our Magnus/Dyson-based propagator calculation with respect to Magnus order. Dashed lines are the QuTiP reference we converge to, and dotted lines are visual aids. The relative and absolute discrepancies of the data on the left subplot are plotted on the right subplot.}
    \label{fig:magnus_convergence}
\end{figure}

As we include more terms in Equation~\eqref{eq:magnus_expansion}, the infidelity computed from our Dyson/Magnus-based propagator should converge onto the QuTiP-predicted infidelity for the effective Hamiltonian. We demonstrate this explicitly in Figure~\ref{fig:magnus_convergence} for the nominal rectangular (unshaped) drive, which expectedly predicts a large infidelity, and the FM ($N=16$) solution sequence from Figure~\ref{fig:numerical_results} and Table~\ref{tab:example_sequences}, which predicts a low infidelity. In the right subplot of the same Figure, we see that the relative error is lowest for optimized solutions, suggesting that the propagator calculation is most accurate for low infidelity gate evolutions. For the purposes of the optimization problem, this is acceptable, since we aim to find minima in the loss landscape anyway. Importantly, we observe a similar convergence behavior as predicted in Ref.~\cite{Kirchhoff}, where the leading OOLD error is accurately captured at fourth order in the Magnus expansion. Even so, for the pulse sequence optimizations in this work, we conservatively expand to fifth order.

During optimizations, we typically set the Fock cutoff of the motional propagators to $50$ quanta; this is sufficient because solution sequences tend to detune further from the motional mode than the nominal detuning to avoid OOLD effects altogether, resulting in the motional occupations $\langle n_M \rangle$ remaining small throughout the entire gate duration. In Appendix~\ref{subsec:lemmy}, for example, $\langle n_M \rangle$ never exceeds one quantum for the $N = 32$ solution sequence. To get a sense for the efficiency gained by the propagator prescription from the previous sub-section, we compare the evaluation times between QuTiP and our fifth-order calculator. Both are set to a Fock cutoff of $50$ quanta, and the QuTiP simulation's tolerances are set by a convergence check on the infidelity. Our QuTiP implementation is not made to track expectation values and utilizes the standard state-vector evolution method. Because we are only evolving the effective Hamiltonian to evaluate $\tilde{\epsilon}$, the Hamiltonian can be specified efficiently to QuTiP as a list of time-independent operators with time-dependent coefficients. Neither method is given access to a GPU. For the unshaped (rectangular) gate in Figure~\ref{fig:magnus_convergence}, our propagator calculator evaluates the infidelity in \SI{0.041}{\second}, while QuTiP does so in \SI{3.361}{\second}. And for the FM $(N=16)$ gate, our propagator calculator evaluates the infidelity in \SI{0.277}{\second}, while QuTiP does so in \SI{9.190}{\second}. These timing measurements are taken on a commercially available laptop.
\subsection{State vs. Averaged Infidelity}
\label{subsec:inf_averaging}

Using the initial state defined in Equation~\eqref{eqn:initial_state_lqg}, the optimizer objective in the previous subsections only accounts for the infidelity associated with the operation $|1_L\rangle|1_L\rangle \rightarrow (|1_L\rangle|1_L\rangle - i |0_L\rangle|0_L\rangle)/\sqrt{2}$. However, the resulting solution sequences must be able to act on arbitrary states in the two-qubit logical codespace and realize the ideal unitary $\hat{U}$ with high fidelity. To assess this, we calculate the average gate infidelity over the full four-dimensional logical Hilbert space.

To avoid performing a continuous Haar average, we exploit the fact that the $60$ pure two-qubit stabilizer states form a state $2$-design. This discrete ensemble reproduces the Haar average of the state fidelity exactly, including contributions from entangled input states. We construct the $60$ stabilizer states in the abstract two-qubit computational basis and map them onto the physical logical codespace through the encoding \(|ij\rangle\mapsto |i_Lj_L\rangle\), where \(i,j\in\{0,1\}\). For each encoded input state \(|\psi_k\rangle\), we numerically evolve the full internal and motional state under the optimized pulse sequence and trace out the motion to obtain the reduced internal density matrix \(\rho_k\). This procedure accounts for residual spin-motion entanglement and population outside the logical codespace. The average infidelity is then calculated as $1- \sum_{k=1}^{60}\langle \psi_k|\hat{U}^{\dagger}\rho_k\hat{U}|\psi_k \rangle/60$, where $\hat{U}$ includes the local $\hat{J}_z^2$ terms. In Figure~\ref{fig:numerical_results}a, we show that despite only optimizing the state infidelity of a single input, the average infidelity over the codespace is nearly identical. The variation in the infidelities, depicted using the blue fill between the minimum and maximum codespace infidelities, is strongly suppressed by $N \gtrsim 4$. Thus, the optimization scheme we describe works well as a general entangling operation, not just for preparation of entangled states.

\section{Effective Hamiltonian Benchmark and Rotating Wave Approximation}
\label{app:hamiltonian_benchmark}
In this work, we derive an effective Hamiltonian that captures the leading-order OOLD physics. It is important to understand in what coupling regimes this effective Hamiltonian accurately estimates the OOLD error. We compute the logical qubit gate infidelity as a function of two-ion Lamb-Dicke parameter $\eta$ using three models:
\begin{enumerate}
    \item The effective Hamiltonian, Equations \eqref{eqn:eff_H1} and \eqref{eqn:eff_H2}, where only the leading OOLD term is retained
    \item The full Hamiltonian \eqref{eqn:int_hamiltonian} but taking the RWA with each order in $\hat{D}(\beta)$
    \item The full Hamiltonian \eqref{eqn:int_hamiltonian}, retaining all terms in $\hat{D}(\beta)$ that couple the spin to the motion
\end{enumerate}

\begin{figure}[H]
    \centering
    \includegraphics[width=1\linewidth]{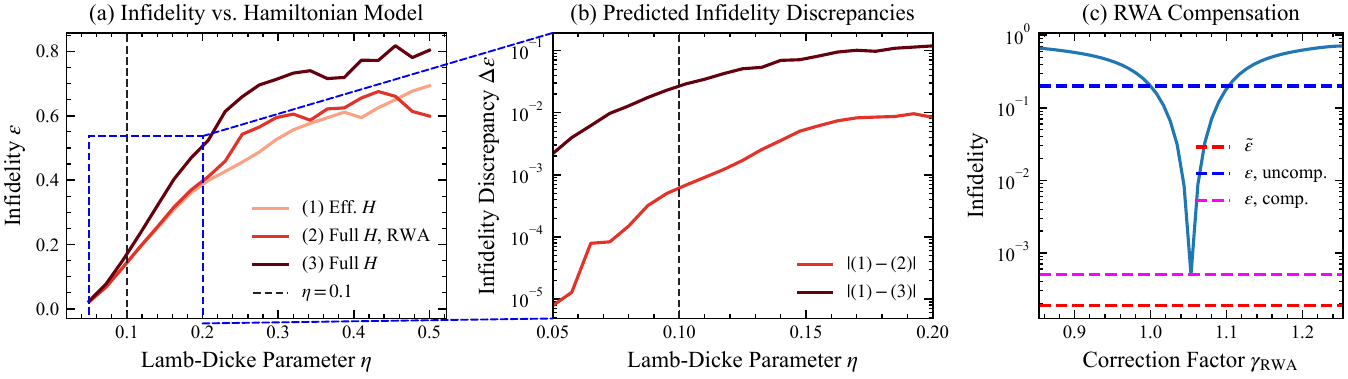}
    \caption{(a) Comparison between predicted logical qubit gate infidelities over a range of Lamb-Dicke parameters based on the three Hamiltonian models: (1) corresponds to the effective Hamiltonian in Equations  \eqref{eqn:eff_H1} and \eqref{eqn:eff_H2}, (2) corresponds to the full Hamiltonian \eqref{eqn:int_hamiltonian} under the RWA, and (3) corresponds to full Hamiltonian \eqref{eqn:int_hamiltonian} without taking the RWA. (b) A zoom-in on the infidelity discrepancy between our effective Hamiltonian and models (2) and (3). (c) Infidelity when applying the same FM sequence using the full Hamiltonian model with RWA compensation in pink, and without this compensation in blue. Compare this to $\tilde{\epsilon}$, the original infidelity resulting from the optimization against the effective Hamiltonian. Most fidelity is recovered following the RWA compensation step.}
    \label{fig:heuristic_benchmark}
\end{figure}

The resulting curves are plotted in Figure~\ref{fig:heuristic_benchmark}a,b. For the Lamb-Dicke parameter used in this work, $\eta = 0.1$, the effective Hamiltonian we have derived is accurate around the $10^{-4}$ level when compared to the full Hamiltonian post-RWA. When including the neglected counter-rotating terms, this agreement worsens to the $10^{-2}$ level. Even with the RWA, our effective Hamiltonian approximation breaks down for sufficiently large $\eta$. For such cases of stronger coupling, the effective Hamiltonian must be adjusted to include more than just the leading-order OOLD term.

The discrepancy is largest between our effective Hamiltonian and model (3). This seemingly suggests that due to degradation of the RWA, pulse shapes that we generate using the effective Hamiltonian infidelity may fail when faced with counter-rotating terms. However, in practice, we can perform a second round of optimization on the overall Rabi frequency to suppress RWA-induced errors. Intuitively, one could imagine rescaling the phase space trajectory areas slightly to compensate for the area lost or gained by the high frequency oscillations introduced by the counter-rotating terms. This scaling is parameterized by a single factor $\gamma_{\text{RWA}}$, taking gate time $\tau \rightarrow \gamma_{\text{RWA}} \tau$ and nominal detuning $\nu \rightarrow \nu / \gamma_{\text{RWA}}$, which has the same effect in phase space as taking gate Rabi frequency $\Omega \rightarrow \gamma_{\text{RWA}} \Omega$. This is a different factor than the one introduced in Section~\ref{sec:numerical_results}, $\gamma$, though their scaling behavior is identical. In practice, $\gamma_{\text{RWA}}$ is an additional factor on top of $\gamma$ serving as a small RWA correction on the optimized gate times and detunings, where the optimization producing $\gamma$ is with respect to the effective Hamiltonian.

In Figure~\ref{fig:heuristic_benchmark}c, we take the FM ($N = 16$) solution sequence generated in Figure~\ref{fig:numerical_results}a for $\eta = 0.1$ using the effective Hamiltonian; according to this model, the infidelity is $\tilde{\epsilon} \approx 1.9 \times 10^{-4}$. Next, we reintroduce the counter-rotating terms dropped from the RWA. With these terms left uncompensated, this model predicts $\epsilon \approx 2.0 \times 10^{-1}$. We minimize the infidelity with respect to $\gamma_{\text{RWA}}$ to perform RWA compensation, and find $\gamma_{\text{RWA}} \approx 1.053$ using SciPy's implementation of the bounded Brent algorithm \cite{Brent1973}, resulting in $\epsilon \approx 5.0\times 10^{-4}$. This last step allows us to retain most of the fidelity achieved by optimizing against the effective Hamiltonian. For $^{40}\text{Ca}^{+}$ and $\SI{860}{\nano\meter}$ Raman wavelength fixed, two-ion $\eta = 0.1$ corresponds to a trap frequency of $\omega_{\text{COM}} \approx 2\pi \times \SI{0.68}{\mega\hertz}$; thus, $\Omega/\omega_{\text{COM}} \approx 0.29$, which explains why the counter-rotating terms need an approximately five-percent scaling. The parameter-free model curves in Figure~\ref{fig:closure_shift} and Figure~\ref{fig:joint_closure} do not require this scaling because in the experiments, the trap frequency is set to $\omega_{\text{COM}} \approx 2\pi \times \SI{2.0}{\mega\hertz}$ and the Raman Rabi frequency is measured to be $\Omega \approx 2\pi\times\SI{200}{\kilo\hertz}$, so $\Omega/\omega_{\text{COM}} \approx 0.1$. Excitation of the counter-rotating terms is further suppressed by the fact that we used a single ion in the experiments, so the unwanted transition amplitude is $\sqrt{2}$ times smaller. More details on the experimental parameters can be found in Appendix~\ref{app:experimental_details}.
\section{Comparison to Existing Methods}
\label{app:comparisons}
We compare our FM sequences with two established methods for suppressing residual spin-motion entanglement: Walsh modulation and adiabatic frequency ramping. We also consider lemniscate-trajectory pulse shaping, a method designed specifically to mitigate OOLD errors. Walsh modulation suppresses residual displacement through prescribed reversals of the SDF, which refocus errors accumulated during different portions of the gate. Adiabatic frequency ramping instead varies the motional detuning slowly and continuously so that the motion returns to the phase-space origin with little residual excitation. Finally, lemniscate pulse shaping utilizes an analytically constructed figure-eight trajectory to cancel the leading OOLD contribution, providing the most direct comparison with our OOLD-tailored FM sequences. For each, we compare gates with the same duration at fixed maximum gate amplitude $\Omega = \Omega_* =  2\pi \times \SI{200}{\kilo\hertz}$ and evaluate all gate protocols using the same OOLD-sensitive model. Unless stated otherwise, the two-ion Lamb-Dicke parameter is set to $\eta = 0.1$. Just as in Section~\ref{sec:numerical_results}, we specialize to logical qubit gate performance because this multi-level entangling gate is the one most susceptible to OOLD errors.

\subsection{Walsh Modulation and Multi-Loop Gates}
\label{subsec:loopties}
Walsh modulation is a form of dynamical error suppression in which the sign of the SDF is reversed according to a piecewise-constant, $k$-th order Walsh function: $W_k$  \cite{Ball2015, Walsh1923}.  For $k=2^p-1$, increasing $p$ cancels successively higher orders of the residual motional displacement, providing increasing robustness to slowly varying detuning and timing errors \cite{Hayes2012}. This robustness comes at the cost of a longer gate time $\tau_{\text{Walsh}}$. In particular, for a fixed Rabi frequency $\Omega$, the nominal gate time $\tau_0$ is given by Equation \eqref{eqn:nominal}, and the resulting Walsh-modulated gate time is $\tau_{\text{Walsh}}[k] = \tau_0 \sqrt{k+1}$, with corresponding motional detuning $\delta_{g, \text{Walsh}} = 2\pi \sqrt{k+1} / \tau_0$. Walsh modulation therefore provides a benchmark for the trade-off between gate duration and robustness. We compare each Walsh gate with an OOLD-tailored FM gate constrained to have the same duration, allowing their OOLD infidelities to be compared at fixed gate time (see Figure~\ref{fig:comp_w_walsh} in the main text). To account for the uniform Debye-Waller reduction of the SDF \cite{MS2001}, for each Walsh order $k$, we perform a single-parameter optimization over $\gamma_{\text{tune}}$, in an identical fashion to the RWA compensation of Appendix~\ref{app:hamiltonian_benchmark}. Our OOLD sequences are forced to match the resulting adjusted gate times. For the first point in the comparison, the number of FM pulses is set to $N=16$. At each longer target gate time, we increase $N$ in proportion to the gate duration, keeping the duration of each pulse approximately constant. Additionally, in Appendix~\ref{subsec:lemmy}, we argue that by making many small loops in phase space, we are able to avoid OOLD errors altogether. Thus, a natural point of comparison is with a multi-loop rectangular gate as a baseline. The nominal detuning and gate time prescriptions are the same as with Walsh modulation, but the drive phase is left unchanged. For each value of loop number $K = k+1$, we perform an optimization over $\gamma_{\text{tune}}$, resulting in the ``multi-loop" curve in Figure~\ref{fig:comp_w_walsh}.

\subsection{Adiabatic Frequency Ramping}
\label{subsec:sg}
Recent work on geometric phase gates has demonstrated fidelities exceeding $99.99\%$ using only Doppler cooling \cite{Hughes2025}. The central idea is to suppress residual spin-motion entanglement by adiabatically varying the motional detuning $\delta_g$, producing so-called ``smooth gates.'' Although this technique was not developed for laser-based gates or for mitigating OOLD errors, we find that it suppresses OOLD errors in our logical qubit gates remarkably well. It therefore provides a useful point of comparison for our explicitly optimized FM sequences.

The adiabatic condition for this process is

\begin{align}
    \xi(t) &= \frac{\dot{\zeta}(t)}{\delta_g(t)}, \qquad
    \left|\frac{\dot{\xi}(t)}{\delta_g(t)}\right| \ll 1 ,
    \label{eqn:adiabatic_cond}
\end{align}
where $\zeta(t)$ is the real, dimensionless displacement parameter describing the instantaneous spin-dependent equilibrium position of the ion pair in the frame rotating with the drive. Thus, we may interpret Equation \eqref{eqn:adiabatic_cond} as requiring this equilibrium position to accelerate slowly enough for the ions' motion to follow it without acquiring residual excitation. In particular, the resulting phase-space trajectories from the adiabatic gate are origin-centered, such that if the adiabatic condition is sufficiently satisfied, they will spiral back to the origin, suppressing residual spin-motion entanglement.

\begin{figure}[H]
    \centering
    \includegraphics[width=1\linewidth]{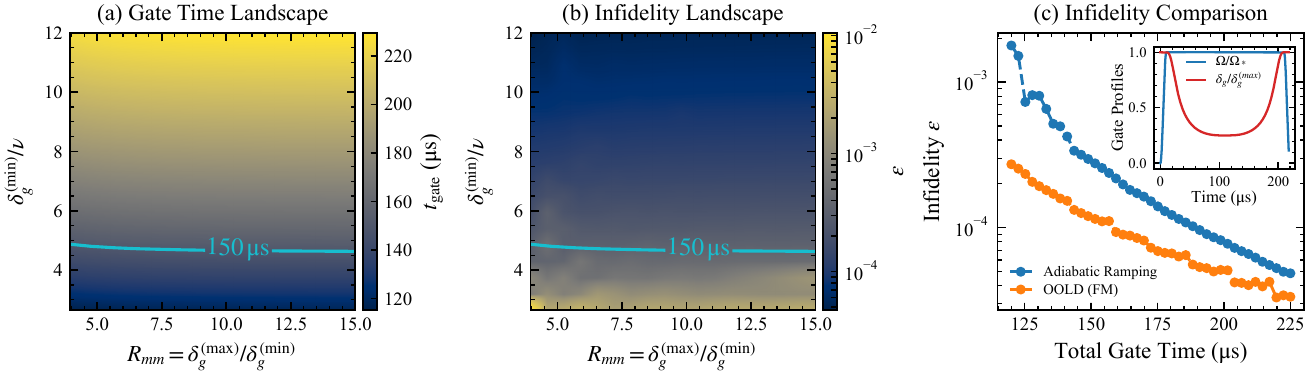}
    \caption{QuTiP simulation results for adiabatically ramped gates. Resulting gate times (a) and infidelities (b) are interpolated from a large 2D grid of minimum and maximum relative motional detunings: $\delta_g^{(\text{min})}/\nu$ and $\delta_g^{(\text{max})}/\nu$, respectively. To compare our OOLD-tailored FM sequences to these smooth gates, we choose the lowest infidelity gate along a fixed gate time contour. The \SI{150}{\micro\second} contour is drawn explicitly in (a) and (b). (c) Infidelity comparison between our OOLD-tailored FM pulse sequences and adiabatically ramped gates. Inset: Example amplitude and frequency profiles used for the $\sim \SI{200}{\micro\second}$ gate as prescribed in Ref.~\cite{Hughes2025}.}
    \label{fig:comp_w_sg}
\end{figure}

To compare our FM sequences with these smooth gates, we apply the frequency and amplitude profiles (see inset of Figure~\ref{fig:comp_w_sg}c) provided in Ref.~\cite{Hughes2025} to our effective Hamiltonian. We simulate a large two-dimensional grid of minimum and maximum motional detunings, and for each, we find the gate time that minimizes the resulting infidelity. From each simulation, we extract the total gate time and infidelity. The resulting landscapes are plotted in Figure~\ref{fig:comp_w_sg} (a) and (b) as functions of the minimum relative motional detuning $\delta_g^{(\text{min})}/\nu$ and the max-min detuning ratio $R_{mm} = \delta_g^{(\text{max})} / \delta_g^{(\text{min})}$. For each gate time, we then determine the minimum infidelity along the corresponding constant-time contour and use this gate time as a hard constraint in our FM optimizer. As with the Walsh modulation comparison, we increase $N$ in proportion to the target gate time increase. Compared with the detuning profiles proposed in \cite{Hughes2025}, our tailored FM sequences achieve lower OOLD error at equal gate time over the range shown in Figure~\ref{fig:comp_w_sg}c.  

The improvement factor from our FM sequences is greatest for shorter gate times where the adiabatic condition is hardest to satisfy, reaching a maximum of $\sim 6.5\times$ at around $\SI{120}{\micro\second}$.  This factor suggests that for the same infidelity, one can enact faster gates with the FM sequences discussed in this work. As was the case with Walsh modulation, this could be of interest if one's experimental implementation is dominated by sources of white noise which directly penalize gate time, such as Raman scattering errors, metastable-state decay errors, or motional heating errors. It is important to interpret these results with the context that the adiabatic profiles were not proposed as a means of mitigating OOLD errors. Indeed, the authors' theory assumes the Lamb-Dicke approximation, which is appropriate given that these gates were implemented using magnetic field gradients. Nevertheless, adiabatic detuning ramps prove highly effective at suppressing sources of spin-motion entanglement generally.

Our optimized pulse-sequence approach offers several additional benefits. First, as we gleaned from Figure~\ref{fig:comp_w_sg}(c), our FM gates can be performed faster at the same simulated infidelity. Second, the authors of Ref.~\cite{Hughes2025} leave optimization of the smooth-gate detuning profile to future work, whereas our sequences are optimized directly with respect to the OOLD error. Third, the loss function $\mathcal{L}$ can be readily extended to incorporate other error mechanisms. 

\subsection{Lemniscate-Trajectory Pulse Shaping}
\label{subsec:lemmy}
\begin{figure}[H]
    \centering
    \includegraphics[width=1\linewidth]{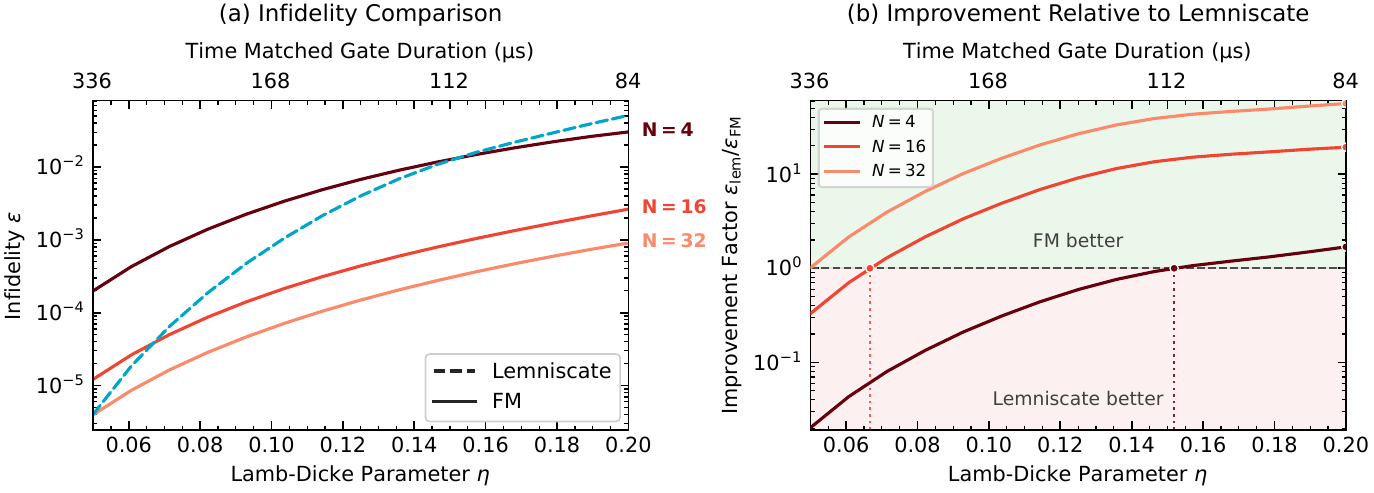}
    \caption{(a) Time-matched infidelity comparison between the lemniscate pulse-shaping and our FM solution sequences ($N = 4, 16, 32$) over a range of couplings and resulting gate times. The coupling--gate time relation is set by Equation \eqref{eq:lem_t_gate}. (b) For the curves in (a), we calculate the relative improvement factor (the infidelity reduction factor) $\epsilon_{\text{lem}}/\epsilon_{\text{FM}}$ achieved by the various FM sequences over the lemniscate prescription.}
    \label{fig:lemniscate_infidelities}
\end{figure}

The authors in Ref.~\cite{Anikin2026} identify that OOLD effects result in overwhelming infidelities when preparing Greenberger–Horne–Zeilinger (GHZ) states of an ion chain \cite{Molmer1999, Greenberger1990}. OOLD contributions become relevant as the number of ions in the chain, $N_{\text{ions}}$, increases. As more ions are introduced, the possible SDF component range is $M_{\text{GHZ}} \in \{- \frac{1}{2} N_{\text{ions}}, \cdots ,+ \frac{1}{2} N_{\text{ions}}\}$ in increments of $1$. Thus, when $N_{\text{ions}} = 10$, this corresponds to the logical qubit gate SDF range, with one important caveat: the Lamb-Dicke parameter in the multi-ion chain is suppressed as $\sim N_{\text{ions}}^{-1/2}$. After compensating for this scaling difference, OOLD mitigation of the GHZ chain exhibits the same SDF components at $N_{\text{ions}} = 50$ as our logical qubit gate. Anikin \textit{et al.} propose OOLD mitigation via a formation of lemniscate phase space trajectories, which can be analytically constrained to be insensitive to OOLD errors. The resulting phase space trajectories at time $t$ during the gate evolution are parameterized by the values of $A$ and $a$, such that 

\begin{align}
    \langle x\rangle / x_0 & = 2AM \left[1- \cos\left(\frac{2\pi}{\tau_{\text{lem}}} t\right)\right] 
\end{align}

\begin{align}
    \langle p \rangle / p_0 &= 2AM \sin\left(\frac{2\pi}{\tau_{\text{lem}}} t\right) \left[1-a+a\cos\left(\frac{2\pi}{\tau_{\text{lem}}} t\right)\right]
\end{align}
where $\langle x\rangle/x_0 = 2\text{Re}[\alpha]$ and $\langle p\rangle/p_0 = 2\text{Im}[\alpha]$ are the dimensionless phase space quadratures for coherent state amplitude $\alpha$ and $M$ is the SDF component. The dimensionless parameter $A$ sets the overall scale of the trajectory, and therefore the geometric phase accumulated after the gate duration: $\tau_{\text{lem}}$, while the dimensionless parameter $a$ controls its shape, including the relative sizes of its two oppositely oriented lobes. We begin with the prescribed parameters of $a = a_0 \equiv 0.7274789$ and $A = A_0 \equiv 0.95778915$, which the authors find by enforcing constraints on the accrued geometric phase and cancellation of higher-order motional contributions. Because we hold the maximum gate amplitude fixed across all gate implementations, a given value of $\eta$ uniquely sets the total gate time via

\begin{align}
    \tau_{\text{lem}} = \frac{4\pi A_0}{\eta\Omega_*} \max_u\left|e^{-iu} - a_0(\cos u - \cos2u)\right|
    \label{eq:lem_t_gate}
\end{align}
where $u = 2\pi t / \tau_{\text{lem}}$ is the dimensionless time variable and the maximum is taken over one complete trajectory, $u\in [0, 2\pi)$. We scan $\eta$, and for each point, we perform the maximization over $u$ to get the nominal lemniscate gate time, which is $\sqrt{2}$-times longer in the echoed case. This constrains both the shape and duration of the pulse shaping, allowing us to simulate the resulting dynamics in QuTiP. Additionally, for each point, we optimize over $\gamma_{\text{tune}}$ as in the Walsh comparison to compensate for the Debye-Waller reduction. We restrict our optimizer to find the best $N$-pulse FM sequence with the same $\gamma_{\text{tune}}$-compensated duration for $N = 4, 16, 32$.  The resulting infidelities for both methods are plotted in Figure~\ref{fig:lemniscate_infidelities}a. In Figure~\ref{fig:lemniscate_infidelities}b, we plot the infidelity ratio between the lemniscate and FM methods: $\epsilon_{\text{lem}} / \epsilon_{\text{FM}}$, and find that for sufficiently large $\eta$ ($\eta \gtrsim$0.15), even a modest number of FM pulses (e.g. $N= 4$) result in a relative improvement over the time-matched counterpart. This critical value for $\eta$, where our FM sequences result in a fidelity win over lemniscate pulse-shaping, can be pushed toward lower $\eta$ by optimizing more pulses. For $N = 16$, the critical value has been pushed down to $\eta \gtrsim 0.067$, and for $N = 32$, it has been pushed down to $\eta \gtrsim 0.05$.

\begin{figure}[H]
    \centering
    \includegraphics[width=1\linewidth]{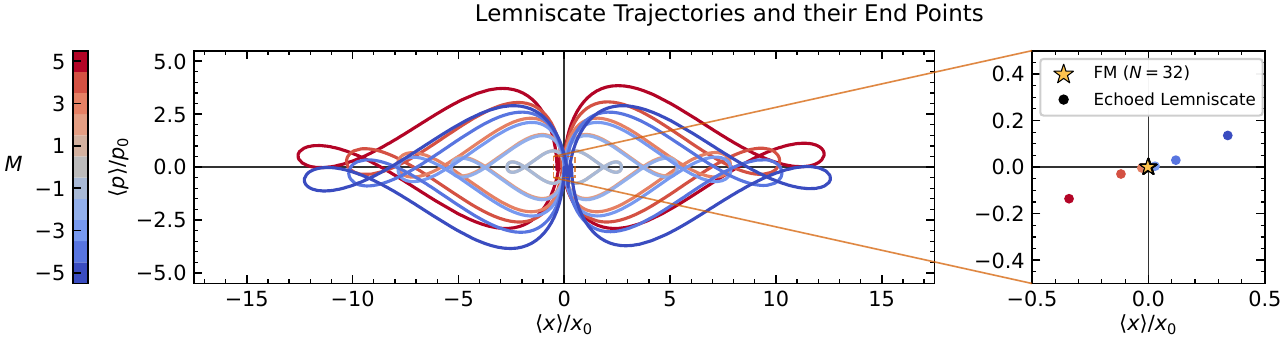}
    \caption{Echoed lemniscate phase space trajectories resulting from applying the example profile ($A = A_0$, $a = a_0$) in Ref.~\cite{Anikin2026} for $\eta = 0.1$. The zoom-in box shows where the phase space trajectories end up at the end of the gate, with the golden-star scatter points corresponding to the end points of a time-matched FM ($N=32$) sequence.}
    \label{fig:lemniscate_trajectories}
\end{figure}
\begin{figure}[H]
    \centering
    \includegraphics[width=1\linewidth]{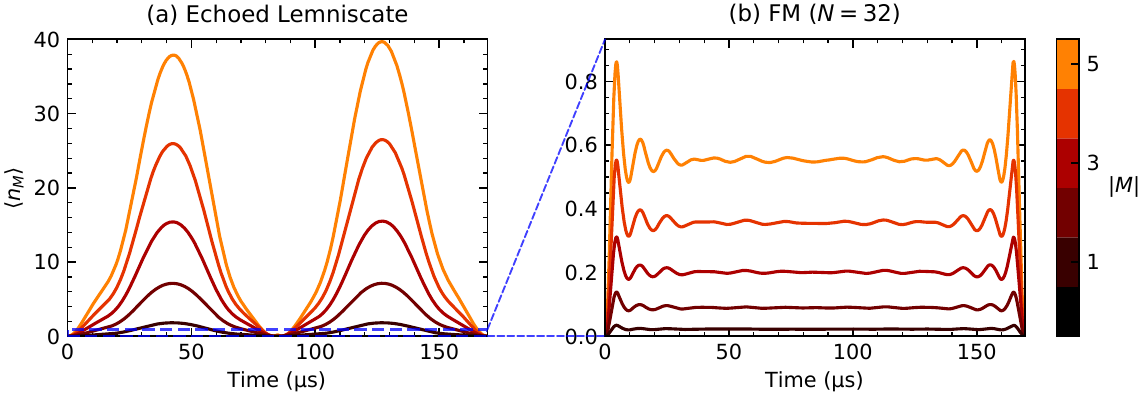}
    \caption{The motional occupations $\langle n_M\rangle$ for each SDF component during the time-matched (a) echoed-lemniscate and (b) FM ($N=32$) logical qubit gates. The blue dashed lines provide a direct scale comparison between the vertical axes, highlighting the disparity in motional excitation across the two cases.}
    \label{fig:lemniscate_occupations}
\end{figure}

To understand where this improvement arises from, we consider the simulation results for the lemniscates at $\eta = 0.1$, and plot their respective phase space trajectories and motional occupations $\langle n_M \rangle$ over the gate duration. The zoom-in of Figure~\ref{fig:lemniscate_trajectories} shows that our FM $(N=32)$ solution sequence is able to better close its phase space trajectories. In Figure~\ref{fig:lemniscate_occupations}, we see why this is the case: the lemniscate motional occupations become highly excited throughout the gate time, even after echoing. Thus, even small relative loop closure errors are exacerbated. The motional occupations become large because the lemniscate trajectories arrange two oppositely oriented lobes so that a nonlinear phase integral cancels. Because the two lobes contribute with opposite signs, their signed geometric phase contributions partially cancel. The trajectory still needs to acquire a non-zero net entangling phase, so it must make large excursions in phase space. This plot highlights the key difference in our OOLD mitigation strategy compared to the lemniscates: our FM sequences trade one large excursion for repeated smaller excursions, making them highly insensitive to OOLD effects. Solution sequences detune further from the COM mode, on average, to keep the motional populations low throughout the entirety of the gate, such that the ions' spatial wavefunction rarely explores the optical field's non-linear regions in the first place. Because other sources of error, namely motional dephasing, scale with the motional populations, this is a desirable property of our approach to OOLD mitigation.

\section{Robustness to Parameter Drift}
\label{app:robustness}

\begin{figure}[H]
    \centering
    \includegraphics[width=1\linewidth]{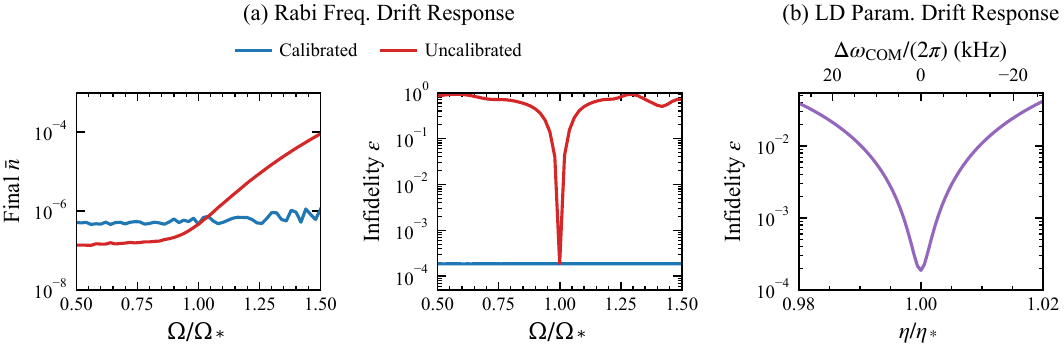}
    \caption{(a) Final averaged motional occupations $\overline{n}$ and infidelity with and without calibration via $\gamma$ over a range of Rabi frequencies. (b) OOLD error versus Lamb-Dicke parameter drift after performing a gate using an FM pulse sequence designed for $\eta = \eta_*$. For a constant Raman wavevector, $\eta/\eta_*$ corresponds to a trap frequency drift $\Delta\omega_{\text{COM}}$.}
    \label{fig:numerics_robustness}
\end{figure}

Our optimized sequences exhibit a number of desirable properties. First, these solutions maintain loop closure for a wide range of Rabi frequencies, not just for the one used to generate the sequence, $\Omega_{*}$. This is possible because our solution sequences keep excursions in phase space small, so the dynamics are nearly linear and the closure is nearly independent of $\Omega$ (see the averaged final motional occupation $\overline{n}$ in Figure~\ref{fig:numerics_robustness}a). This is what allows us to perform the single-loop experiment in Section~\ref{sec:experimental_results} without having to regenerate a sequence for each measured Rabi frequency. To recover the optimal gate fidelity, we may calibrate the solution sequence by scanning a single parameter, $\gamma$, which takes $\delta_g \rightarrow \delta_g  / \gamma $ and $\tau \rightarrow \gamma \tau$ (see the logical qubit gate infidelity curves in Figure~\ref{fig:numerics_robustness}a). This transformation just scales the loops in phase space by $\gamma$, which is the same effect as taking $\Omega \rightarrow \gamma \Omega$. Thus, even though these sequences are generated for a particular Rabi frequency $\Omega_*$, calibrating via parameter $\gamma$ makes the sequence viable for a wide range of Rabi frequencies; this makes our shaped gate robust against slow laser power drifts. Note however that the calibrated gate itself is quite sensitive to $\Omega$. This is a general property of the large-phase multi-level gates, which require intensity stabilization on the order of $\sim 0.1\%$ \cite{debry2026}. 

Second, these sequences are generated for a particular Lamb-Dicke parameter $\eta = \eta_*$; or, assuming a constant Raman wave-vector, a particular trap frequency. In principle, one would have to generate a new sequence for each trap frequency in an experiment; however, we show in Figure~\ref{fig:numerics_robustness}b that the trap frequency must drift more than $\sim 6$ kHz to increase the infidelity by an order of magnitude. This is much higher than typical trap frequency drifts we measure in the lab, which are on the order of \SI{10}{\hertz\per\hour}. This figure assumes that the Lamb-Dicke parameter differs from the one the sequence was optimized for, but that there is no detuning error. This corresponds to the situation where the Raman frequency difference has been properly calibrated at the new trap frequency, but the resulting $\eta \neq \eta_*$. Because in practice, a trap frequency drift appears first as a detuning error, we also test our solution sequences' robustness to some drift in the nominal detuning: $\Delta\nu$. As a baseline for inherent detuning robustness, we compare our FM sequence performance to Walsh modulation. In particular, we use the same duration-matched FM sequences from Figure~\ref{fig:comp_w_walsh} used to compare against Walsh functions $W_1$, $W_3$, and $W_7$. 

\begin{figure}[H]
    \centering
    \includegraphics[width=1\linewidth]{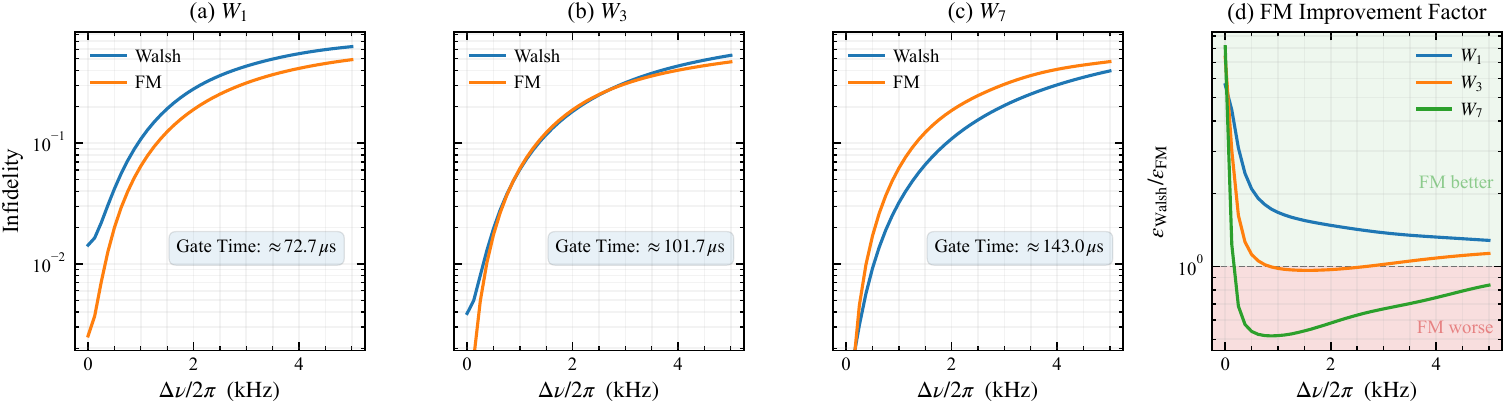}
    \caption{(a)-(c) Logical qubit gate infidelity versus detuning error $\Delta\nu$ for Walsh functions $W_1$, $W_3$, and $W_7$ and their duration-matched FM counterparts from Figure~\ref{fig:comp_w_walsh}. (d) For each duration-matched comparison, we plot $\epsilon_{\text{Walsh}}/\epsilon_{\text{FM}}$, where values over unity indicate $\Delta\nu$ for which our FM sequences improve upon Walsh modulation.}
    \label{fig:detuning_robustness}
\end{figure}
We plot the resulting infidelity curves in subplots (a)-(c) of Figure~\ref{fig:detuning_robustness}. Subplot (d) shows the ratio of the resulting Walsh infidelity to the resulting FM infidelity: $\epsilon_{\text{Walsh}} / \epsilon_{\text{FM}}$; we improve upon Walsh when this ratio exceeds one. In this analysis, we find that our FM sequence duration-matched to $W_1$ is comfortably more robust to $\Delta\nu$ over the detuning range considered. By $W_3$, the FM advantage is suppressed for most of the range, save for small detuning errors ($\Delta\nu \lesssim 2\pi \times \SI{1}{\kilo\hertz}$ ). For Walsh-order seven and above, our FM sequences perform worse throughout most of the detuning range, and the break-even point is pushed toward smaller $\Delta\nu$. Thus, the results from our Walsh comparison in Appendix~\ref{subsec:loopties} and Figure~\ref{fig:comp_w_walsh} can be interpreted as sacrificing detuning robustness for infidelity (or gate duration) reductions. 

\section{Example Pulse Sequences}
\label{app:example_sequences}
\begin{figure}[H]
    \centering
    \includegraphics[width=0.85\linewidth]{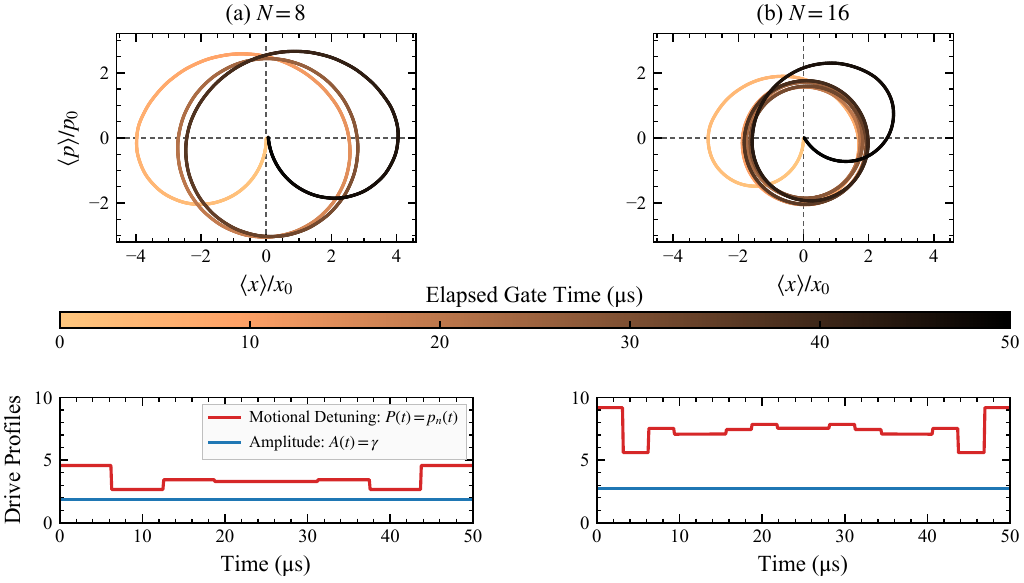}
    \caption{$M = +5$ phase space trajectories for the example sequences listed in Table~\ref{tab:example_sequences}: $N = 8$ (a) and $N = 16$ (b). Their evolution in phase space during the gate is depicted using the color map shown below the trajectories. Their respective drive profiles, including on the nominal detuning $P(t) = p_n(t)$ and on the gate Rabi frequency $A(t) = \gamma$, are pictured in the bottom row.}
    \label{fig:example_sequences}
\end{figure}

Here we present example FM pulse sequences for $N = 8$ and $N = 16$ optimized for $\eta_* = 0.1$; these are the pulse sequences in the inset of Figure~\ref{fig:numerical_results}a and with corresponding scatter points in the main sub-figure. Recall that for an $N$-pulse sequence, we optimize $N/2 +1$ parameters: one amplitude scaling applied to all $N$ pulses: $\gamma = \Omega / \Omega_*$, and $N/2$ relative detunings on the nominal detuning $\nu$. We include the largest phase space loops ($M = +5$) resulting from each example FM sequence in Figure~\ref{fig:example_sequences}. The sequences are implemented directly using an AWG-based ARTIQ Phaser card \cite{phaser}. An FM-based approach allows us to apply the OOLD-mitigating pulses while simultaneously stabilizing a flat laser amplitude, the most experimentally convenient choice for our  experimental control system. In practice, we do not scale the gate amplitude based on $\gamma$. Instead, we extend the gate time, and reduce the detuning, according to the same scaling relationship discussed in Appendix~\ref{app:robustness}. Thus, reading off Table~\ref{tab:example_sequences}, the $N = 8$ sequence in Figure~\ref{fig:numerical_results}a would have a duration of $\sim \SI{50}{\micro\second}\times 1.87$ and the $N = 16$ sequence would have a duration of $\sim \SI{50}{\micro\second}\times 2.73$. 

\begin{table}[ht]
\centering
\small
\begin{tabular}{|c|c|c|c|c|c|c|c|c|c|c|}
\hline
$N$&
$\gamma$ & 
$p_1$ & 
$p_2$ &
$p_3$ & 
$p_4$ & 
$p_5$ & 
$p_6$ & 
$p_7$ & 
$p_8$ &
$\Delta t$ ($\SI{}{\micro\second}$)\\
\hline\hline
$8$&
$1.8695$ & 
$4.5725$ & 
$2.6520$ &
$3.4334$ & 
$3.2924$ & 
$$ & 
$$ & 
$$ & 
$$ &
$6.244$\\
\hline
$16$&
$2.7334$ & 
$9.1929$ & 
$5.5936$ &
$7.5402$ & 
$7.0702$ & 
$7.0869$ & 
$7.4422$ & 
$7.8595$ &
$7.5456$ &
$3.122$\\
\hline
\end{tabular}
\caption{Relative detunings $p_n$ defining the piecewise-constant FM profiles. Symmetry about the gate duration is enforced such that $p_n = p_{N +1 - n}$ and a global scaling $\gamma$ on the gate Rabi frequency is optimized for. $\Delta t$ is the pulse duration for the $N$ pulses before stretching by $\gamma$.}
\label{tab:example_sequences}
\end{table}

\section{Experimental Details}
\label{app:experimental_details}
This Appendix expands on the two OOLD mitigation experiments described in Section~\ref{sec:experimental_results}. In Table~\ref{tab:experimental_details}, we report the Rabi and trap frequencies measured prior to the respective experimental sequences, as well as the Lamb-Dicke parameters for both the Raman beams driving the phase space trajectories and the $\SI{729}{\nano\meter}$ laser used for the sideband pulse readout of the motional state. 

The Raman Rabi frequency $\Omega$ is measured using a calibration Raman pulse right before the main experimental sequence. We prepare the ion in the $m_J = -5/2$ sub-level and pulse the Raman beams for time $T$. After the Raman interaction, we perform a resonant $\SI{729}{\nano\meter}$ RSB pulse. Repeating this sequence for many values of $T$, we fit to a model for the probability of driving such a transition, where the only free parameter is $\Omega$. We collect the single-loop data immediately after; the simulation curve overlays in Figure~\ref{fig:closure_shift} and Figure~\ref{fig:joint_closure} use the $\Omega$ extracted from the calibration pulses. We are able to prepare into the various $m_J$ states in the $D_{5/2}$ manifold, after optically pumping into one of the $S_{1/2}$ sub-levels, with a fidelity of $99.02(3)\%$. In both the single- and three-loop experiments, each data point corresponds to $100$ shots of the experimental sequence, from which we compute a best value and $68\%$ confidence intervals for error bars. 

\begin{table}[H]
\centering
\small
\begin{tabular}{|c|c|c|c|c|}
\hline
&
$\Omega/(2\pi \times \SI{}{\kilo\hertz})$ &
$\omega_{\text{COM}}/(2\pi \times \SI{}{\mega\hertz})$ &
$\eta_{\text{1-ion}}^{(\text{Raman})}$ &
$\eta_{\text{1-ion}}^{(729)}$ \\
\hline\hline
Single-loop &
$222(2)$ &
$\SI{1.9570664 \pm 0.0000069}{}$ &
$0.0831$ &
$0.0693$ \\
\hline
Three-loop &
$\SI{172 \pm 3}{}$ &
$\SI{1.9532003 \pm 0.0000065}{}$ &
$0.0831$ &
$0.0695$ \\
\hline
\end{tabular}
\caption{Experimental parameters for the single- and three-loop closure experiments.}
\label{tab:experimental_details}
\end{table}

\begin{figure}[H]
    \centering
    \includegraphics[width=.66\linewidth]{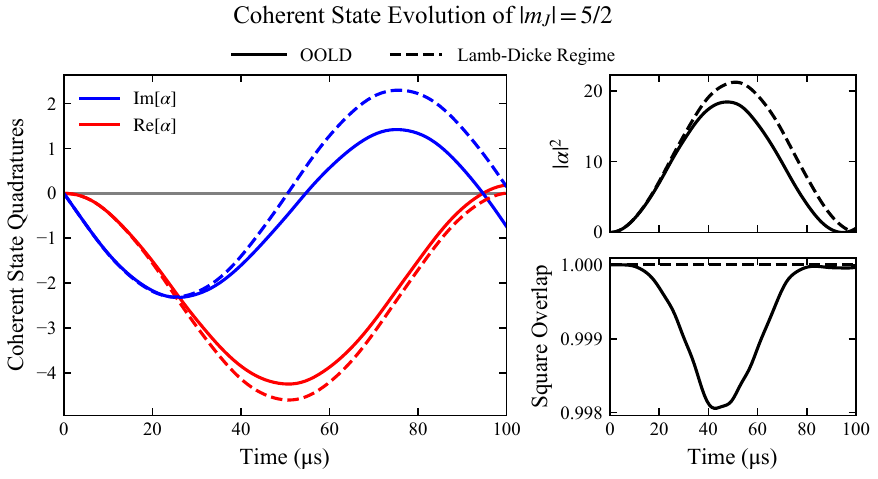}
    \caption{Coherent state quadratures $\text{Re}[\alpha]$ and $\text{Im}[\alpha]$, and thus $|\alpha|^2$, depart from the Lamb-Dicke predicted forms. However, they still describe, to a good approximation, some other coherent state. By optimizing the coherent state parameter $\alpha$ at each time step, the square overlap with a generic coherent state remains close to unity. These curves are generated using the Rabi frequency and trap frequency measured in the single-loop, unshaped drive experimental sequence (see Table~\ref{tab:experimental_details}).}
    \label{fig:staying_coherent}
\end{figure}

To measure the final excited motional population resulting from the FM and unshaped drives, we sweep the sideband pulse duration at the end of each interaction and fit to a coherent state model with some thermal state initialization ($\overline{n}_0 = \SI{0.034\pm 0.021}{quanta}$, measured independently) to extract $\overline{n}$. Despite OOLD effects, we found numerically that the motional state remains, to good approximation, a coherent state throughout the evolution. OOLD effects are relevant in that the coherent state parameter's evolution is no longer described by Equation~\eqref{eqn:circle_fn_steane}. For each time step in Figure~\ref{fig:staying_coherent}, we compute the square overlap between the QuTiP state-vector and a generic coherent state. We maximize this overlap in a two-parameter optimization over the real and imaginary parts of the coherent state parameter. Post-optimization, the square overlap remains close to $1$ (it never falls below $99.8\%$). Thus, the Raman interaction is still well-described by coherent state evolution and our method for extracting $\overline{n}$ remains well-justified.

In Table~\ref{tab:pulse_sequence_details}, we provide the sequences used to enact the OOLD mitigation. Note that even though $\gamma > 1$ for the optimization solution for the single-loop experiment, we do not scale the gate time and detuning accordingly, effectively taking $\gamma = 1$. As discussed in Appendix~\ref{app:robustness}, the small phase-space excursions afforded by our FM sequences make loop closure relatively insensitive to the overall SDF strength. Since this experiment tests motional closure rather than the accumulation of a target geometric phase, we need not implement the optimized value of $\gamma$. In contrast, we retain the optimized value of $\gamma$ in the three-loop experiment. We begin by computing the nominal gate time $\tau_0$ and detuning $\nu$ for a rectangular (unshaped) logical qubit gate using the measured Raman Rabi frequency; these nominal values utilize the two-ion Lamb-Dicke parameter. To emulate the areas of a logical qubit gate with two ions, we take $\tau_0 \rightarrow \sqrt{2}\tau_0$ and $\nu \rightarrow \nu/\sqrt{2}$, since the SDF is doubled but the Lamb-Dicke parameter is reduced by $\sqrt{2}$. This sets the end of the Raman interaction time in Figure~\ref{fig:joint_closure} for the unshaped drive. We then perform an additional scaling with the $\gamma$ found in the optimization problem, such that $\tau_0 \rightarrow \sqrt{2}\gamma\tau_0$ and $\nu \rightarrow \nu/(\sqrt{2}\gamma)$; this is why the FM $(N=16)$ data in the same figure span a longer Raman interaction time.

\begin{figure}[H]
    \centering
    \includegraphics[width=1\linewidth]{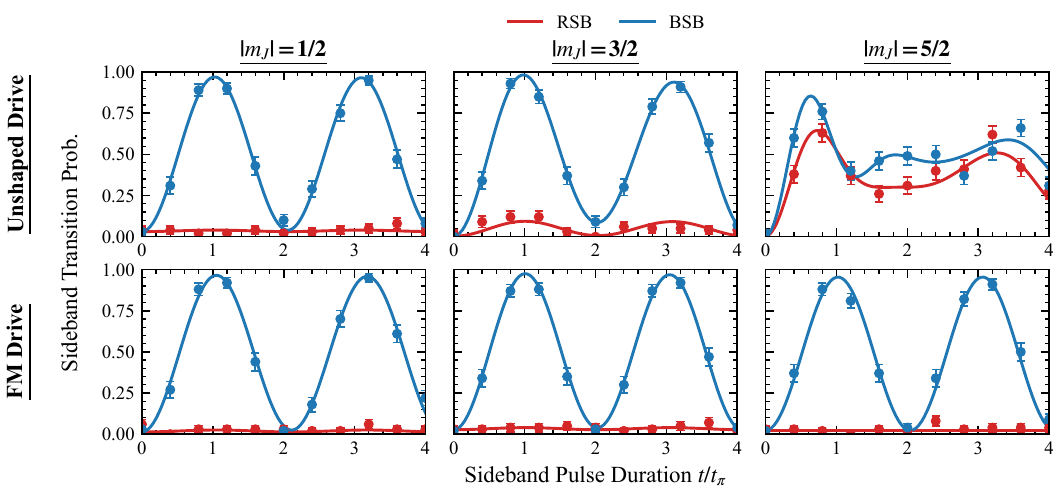}
    \caption{Red sideband (RSB) and blue sideband (BSB) pulse duration scans at the end of the interaction time, from which we extract the values of $\overline{n}$ in Figure~\ref{fig:joint_closure}c.}
    \label{fig:joint_closure_sbs}
\end{figure}

\begin{table}[H]
\centering
\small
\begin{tabular}{|c|c|c|c|c|c|c|c|c|c|c|}
\hline
&
$\gamma$ &
$p_1$ &
$p_2$ &
$p_3$ &
$p_4$ &
$p_5$ &
$p_6$ &
$p_7$ &
$p_8$ &
$\Delta t_{\text{exp}}$ ($\SI{}{\micro\second}$) \\
\hline\hline
Single-loop &
$1.8520$ &
$3.5144$ &
$4.6337$ &
$2.9038$ &
$2.1584$ &
$2.8143$ &
$3.5894$ &
$3.6902$ &
$3.3710$ &
$6.250$ \\
\hline
Three-loop &
$1.8084$ &
$3.6090$ &
$4.5852$ &
$2.8659$ &
$1.9863$ &
$2.5933$ &
$3.4363$ &
$3.4398$ &
$2.9065$ &
$15.797$ \\
\hline
\end{tabular}
\caption{FM ($N=16$) pulse sequences used in the single- and three-loop closure experiments. These sequences were generated using the two-ion fidelity objective with $\Omega_* = 2\pi \times \SI{200}{\kilo\hertz}$ and $\eta_* = 0.083$, where the latter is set to the measured single-ion Lamb-Dicke parameter. The pulse sequence parameters are presented in the same format as in Appendix~\ref{app:example_sequences}, except that $\Delta t_{\text{exp}}$ denotes the experimentally implemented pulse duration, with the optimized time scaling via $\gamma$ applied only in the three-loop experiment.}
\label{tab:pulse_sequence_details}
\end{table}
Here we also include the sideband spectroscopy scans for the three phase-space loops of varying $|m_J|$ value in Figure~\ref{fig:joint_closure_sbs}. Closing all three loops simultaneously is generally not possible with a single unshaped pulse (see top row): the $|m_J| = 1/2$ and $|m_J| = 3/2$ loops close relatively well, but the $|m_J| = 5/2$ loop remains far from the motional ground state. In contrast, we demonstrate simultaneous closure using one of our FM ($N = 16$) solution sequences (bottom row). The improvement is visually clearest for the $|m_J| = 5/2$ loop, where the usual blue sideband Rabi flop, characteristic of cooling to near the motional ground state, is restored. All three loops are returned to (near) their motional ground states at once.

 \end{document}